# Flow-Focusing and Flow-Blurring: The In-Between Regime

Wayne Strasser
Liberty University
1971 University Blvd.
Lynchburg, VA 24515

Nathaniel Morgan
Los Alamos National Lab
125 Central Park Square
Los Alamos, NM 87544

## ABSTRACT

The so-called two-fluid “flow-blurring” atomizer induces strong interphase constructive interference in a pre-mixing region upstream of the atomizer orifice, resulting in efficient atomization of viscous fuels. Its less energetic counterpart, the “flow-focusing” atomizer, exists with different geometries and/or flow conditions. For a fixed geometry, lower gas flowrates and/or higher biofuel flowrates cause flow-blurring behavior to revert to flow-focusing. In doing so, the pre-mixing region disappears, and atomization quality suffers. With the use of a previously validated Volume of Fluid (VOF)-to-Discrete Phase Modeling (DPM) methodology, a new flow regime is discovered which lives between flow-focusing and flow-blurring. This intermediate “flow-undulating-mixing-swirling” regime replaces the multiphase pre-mixing region with an oscillating biofuel-gas meniscus driven by concentric radial waves resulting from instabilities at the gas injection annulus. Bubbles form within this oscillating meniscus and remain trapped in the biofuel jet, but there is no orifice exit shattering that is typically associated with flow-blurring. Mixing across lateral axes and swirling are also exhibited in the biofuel jet due to secondary azimuthal and axial waves. While frequencies in the $1000\ Hz$ range characterize primary radial wave formation, a wide range of time scales evolve as a function of distance from the bubbling/meandering meniscus.

**KEY WORDS:** Instability; Oscillation; Unsteady; Interface

## 1. INTRODUCTION

### 1.1 Background

Creativity in fuel formulation remains at the forefront of propulsion studies [1, 2], and our responsibility to humanity and our environment encourages the exploration of biofuels. Efficient combustion of these fuels demands small droplets in order to maximize fuel interfacial surface area to promote warming, evaporation, and reactions [3]. Pursuant to this goal, atomizer designers seek to disrupt a contiguous biofuel stream to the greatest extent possible while using the least energy. At the root of biofuel primary disintegration is localized biofuel thinning to minimize the work (or distance or time) to separate the biofuel from itself. This can be accomplished mechanically through shear, such as via biofuel pressure drop, air-blast, and effervescence or naturally by instabilities, such as Kelvin Helmholtz, Rayleigh-Taylor, and Rayleigh-Plateau. Relative importance of surface tension versus drag (inertial effects) is quantified by the dimensionless Weber number: $We = \rho_G U_G^2 l/\sigma$, where $\rho$ is density, $U$ is area-averaged velocity magnitude, $l$ is some length scale, $\sigma$ is surface tension, and the subscript “$G$” is for the gas phase. The Ohnesorge number: $Oh = \mu_L/\sqrt{\rho_L \sigma l}$ , where $\mu$ is viscosity and the subscript “$L$” is for the liquid phase, is a sister dimensionless number which compares viscous effects to the product of inertial and surface tension effects. A third number is the gas-liquid mass ratio $= \dot{m}_G/\dot{m}_L$, and a fourth is the gas-liquid momentum ratio $= \rho_G U_G^2/\rho_L U_L^2$. Various empirical formulae for predicting quasi-steady-state droplet diameter are given in terms of $We, Oh,$ gas-liquid mass ratio and/or gas-liquid momentum ratio.

A final dimensionless number which will be of interest herein is the Strouhal number: $St = fWT$, where $f$ is the response dominant frequency for a particular metric and location, and $WT$ is wave time scale to be discussed later. This is because all atomization is unsteady in an Eulerian coordinate system, by definition; discrete droplets passing a fixed point is obviously transient. However, in addition to that simple definition of unsteadiness, interfacial surfaces inside the nozzle inhibit a strongly transient nature birthed by naturally developing local instabilities [4-6]. This might produce constructive or destructive interference with the downstream combustion processes [7, 8].

“Flow-focusing” coaxial air-assisted atomizers are efficient for relatively viscous fuels. The earliest known flow-focusing study is that of Gañán-Calvo [9]. The overall premise is that a central liquid stream surrounded by an annular extensionally accelerating and focusing gas stream stabilizes a liquid meniscus at the nozzle tip from which a jet much smaller than the orifice size is emitted. The jet transitions from varicose instabilities (axisymmetric) to sinuous instabilities (asymmetric) over a range of $We$, the latter of which produces undulating (sometimes called “whipping”) and perhaps even helical behavior (not explicitly stated) in the disturbed/breaking liquid stream. Si *et al.* defined and explored various subsets of flow-focusing regimes, including the modes of cone-shaking, cone-adhering, helical jetting, coexisting jetting, axisymmetric jetting, dripping mode, and dripping faucet [10]. Mode demarcation was set exclusively by gas pressure drop and liquid flow rate, and the authors then explained each of the six modes using instability analyses considering both axisymmetric and asymmetrical modes. Flow-focusing was revisited by Vega et al. by researching instability analyses on various flow-focusing geometries [11]. By considering separately the liquid meniscus and emitted liquid jet, they characterized a global instability (unstable tapering liquid meniscus), local instability (stable liquid meniscus and absolutely unstable emitted liquid jet), and steady jetting (stable liquid meniscus and convectively unstable emitted liquid jet). They also explained details pertaining to optimum values of $H$, $D$, and liquid flow rate, but there was no discussion on azimuthal variability in the meniscus. Particularly, these parameters define the minimum liquid jet diameter before the dripping instability [12]. The undulation/whipping motion of the liquid stream was closely studied by Blanco-Trejo *et al.* over a range of liquid viscosities and geometries [13]. Instability analyses were conducted on perturbations to steady base flows, considering the impact of nozzle design. They distinguished two types of lateral instabilities, absolute (laterally oscillating liquid meniscus) and convective instabilities (not oscillating). An increase in capillary-to-neck distance eliminated the whipping instability, and meniscus oscillation was suppressed by increasing viscosity. Nozzle convergence rate drove the critical values of pressure drop, viscosity, and surface tension for transitioning between the two modes. Rubio et al. investigated transonic flow-focusing atomization [14], predominantly aimed at developing a scaling law for minimum liquid jet diameter and how the law compares with that of incompressible flow. They illustrated that liquid flow rate is the most important parameter and that gas density plays a relatively minor role. An electrolytic jet in a flow-focusing design was pursued by Bisterov *et al.*. Augmented by a sinusoidal electrical current, air was used as the gas feed, and they demonstrated that the liquid jets can be constricted by 79%. Finally, Rubio et al. determined that gas viscosity strongly influences the minimum stable liquid jet diameter and that the preferred gas viscosity depends on the liquid density. Interestingly this was governed by the co-flowing liquid and gas boundary layers where the two streams meet.

In parallel to the aforementioned works, an interesting and related phenomenon has been pursued. It was discovered that, with a simple change in atomizer geometry, the extensional annular gas begins to backflow and inject bubbles into the liquid phase [15]. When gas penetrates the liquid, the liquid local film thickness distribution falls substantially as the gas fights for space in the liquid feed nozzle. Gas phase turbulence involving a cascade of small-scale motions easily ruptures the thin films of liquid. The new, more violent atomization was called “flow-blurring”. While it was stated that the flow regime bifurcation was created by a single parameter $\psi = H/D_O$ ($H$ = capillary-to-orifice distance and $D_O$ = orifice diameter, see Fig. 1) dropping below about 0.25, the present author postulates that gas-liquid ratio and liquid viscosity also play a strong role in the bifurcation point. An atomizer efficiency was defined as the product of surface tension and liquid volumetric flow divided by the product of Sauter mean diameter (SMD) and the summed energy inputs of the gas and liquid. The measured flow-blurring atomization efficiency was astonishingly higher than that of flow-focusing for given set of flow conditions. Benefits of flow-blurring atomization were exploited for low-emission combustion of three different biofuels [3]. They describe flow-blurring as effervescent atomization with gas bubble rupturing as the liquid/gas blend expands through the exit orifice with the drop in pressure. However, the flow-blurring design’s gas feed pressure requirements are lower than typical effervescent geometry [3]. Continuing this line of thought was the work of Jiang and Agrawal providing detailed high-speed image analyses of a flow-blurring atomizer of water with air at a gas-liquid mass ratio of 2.0 [16]. Bubble rupture and fine liquid droplet ejection was evident. Likewise, Hermosín-Reyes *et al.* investigated the viscoelastic polymer chain shear and stretching, along with detailed liquid ligament formation, outside the nozzle [17]. Biofuel in a flow-blurring atomizer was studied by Qavi where gas-liquid mass ratios of 1.0 to 2.5 were considered for droplet size analyses [18]. Higher ratios generally reduced droplet size with no appreciable difference between that of the 2.25 and 2.5 gas-liquid mass ratio. Pressure drop, on the other hand, was very sensitive to gas-liquid mass ratio, rendering higher gas feeds less efficient. Despite the detail presented in that report, no information was provided for the primary atomization region.

Until this point, computational flow-focusing/flow-blurring work has been minimum in the literature. However, Ates *et al.* presented an exhaustive 2-D Smoothed Particle Hydrodynamics simulation tool for flow-blurring atomization [19]. Periodic turbulent structures which generate transient micro-scale ligaments were investigated. Instead of $\psi$, viscosity, or individual gas/liquid flow rates, they determined that the $GLMO$ was the key factor producing the transition between flow-focusing and flow-blurring. They cited the experimental work of Murugan and Kohle as the first evidence of this [20]. Using vortex identifying techniques, they resolved and characterized the dynamic gas-liquid interaction deep in the nozzle. They showed why a flow-blurring nozzle can generate relatively fine droplets even when there was no significant gas penetration (and the implied bubble rupturing upon exit) into the liquid channel. The exclusive use of 2-D particles and lack of explicit gas-liquid interface sub-grid scale (SGS) resolution, on the other hand, prevented detailed 3-D analysis of the moving meniscus and gas-phase penetration which governs ligament and droplet development. Another limitation was the imposition of an “entrainment velocity” to reduce the extent of the computational domain. Finally, it was not clear in their work if their widely varied gas-to-liquid ratio was mass or momentum-based.

Strasser and Jiang [21], more recently, carried out a CFD validation exercise using the same $\psi = 0.25$ (which is at the geometry-based transition point) nozzle and a C-3 biofuel flow scenario, specifically the gas-liquid mass ratio $= 1$, from Jiang’s team’s earlier work [18]. Their study complements Strasser’s prior works in 3-D air-blast transonic atomization computational studies and frequency analyses in [5] and more recently [22]. The impetus for recent validation work is the extreme computational burden of a 3-D time-resolved explicit volume of fluid (VOF) framework. To circumvent a large portion of the computational cost, SGS VOF mass, momentum, and energy is converted and imputed to Lagrangian discrete particles when certain criteria are met. This method is referred to as “VOF-to-DPM” and allows a *much* coarser mesh to be used in regions of post-converted particles. The reader may recall that VOF demands multiple computational cells per resolved droplet, while discrete particle modeling (DPM) requires the reciprocal. The VOF-to-DPM technique will be used herein. Another important finding of that work was the surprising indication that the azimuthal extent of the modeled domain was a pivotal issue; a full $360°$ model is needed for flow-blurring atomization studies. The physical justification for this earlier finding will be made evident in this paper.

The most recent comprehensive exploratory flow-blurring work is that of Ling and Jiang [23]. Using the VOF approach, they varied gas-liquid momentum ratio, density ratio, and Weber number over wide ranges and characterized their effects on droplet production dynamics. Any contiguous liquid fragments with a size smaller than approximately 4 cells were simply removed. As with the work of [19], their work was “planar” or 2-D in nature; it will be demonstrated herein and in [21] that this approach fails to capture a cylindrical system. Others have discovered the importance of 3-D instabilities [24]. Also, their liquid-gas viscosity ratio $\theta$ was limited to $20$, somewhat comparable to that of air-water which is closer to $60$ at ambient conditions. The four regimes of flapping-jet, airblast-jet, bubbly-jet, and flow-blurring were characterized using the VOF method along with vorticity maps. Interestingly, they showed that, while gas bubbles penetrate back into the liquid nozzle only in the bubbly-jet and flow-blurring regimes, the bubble penetration depth must reach a certain value before flow-blurring sets in. The correlated penetration depth to gas-liquid momentum ratio as a function of $We$ was used to assist in regime demarcation.

## 1.2 Objectives

Many features of the 3-D unsteady internal flowfield remain elusive for viscous biofuel flow-focusing/flow-blurring atomizers. This is especially true when the flow-focusing → flow-blurring intermediate regime exists i.e., where there is little-to-no gas penetration and, consequently, no orifice exit bubble eruptions. It will be demonstrated using a validated tool that this intermediate space could be termed the “Flow-Undulating-Mixing-Swirling” regime, replacing the multiphase pre-mixing region with an oscillating biofuel-gas meniscus driven by concentric biofuel waves. Most computational work to date has involved a steady base flowfield and/or 2-D physics. Frequency analyses and velocity cross-correlations showing the pulsating nature of this flow-focusing/flow-blurring intermediate have never been performed, nor has close-up high-resolution evaluation of the internal primary atomization mechanisms in like geometry for a relatively high viscosity C-3 biofuel been carried out. Biofuel flow-focusing/flow-blurring lateral jet mixing has never been identified, and the azimuthally variant meniscal wave formation associated with flow-focusing, flow-blurring, or Flow-Undulating-Mixing-Swirling atomization has not been explored. We seek to characterize the 3-D meniscus and the dynamic nature of Flow-Undulating-Mixing-Swirling for viscous biofuel primary atomization, elaborating on the VOF state of the liquid (before conversion to spherical DPM droplets) where intact biofuel surface features are most informative.

# 2. NUMERICAL APPROACH

## 2.1 Geometry, Mesh, and Boundary Conditions

Fig. 1 depicts all nozzle dimensions, along with an oblique half-model view of the same $\psi = 0.25$ (defined above as the ratio of the capillary-to-orifice distance to the orifice diameter) nozzle from [18]. The orifice diameter $D_O = 1.5$ mm, and orifice area, biofuel feed area, and air annular feed area are all equivalent at $A = 1.77x10^{-6}\ m^2$. Air is radially injected in a plenum which eventually enters the periphery of a central cylindrical biofuel stream (fed from the top of the image) before the mixture passes through a common orifice. The mesh is shown at the bottom of Fig.1; it is 100% hexahedral and is selectively locally refined based on validation [21]. The full $360°$ model contains 67 million total computational cells and is referred to as “M3S-360” in [21]. A uniform mesh length scale $\sim 5\ \mu m$ throughout the entire region where liquid and gas interacted was provided; there are 320 uniformly spaced cells with an aspect ratio of unity across the orifice. High-aspect ratio near-wall cells were not employed for viscous sublayer resolution due to the fact that the dominant player in the flowfield generation is gas-liquid interfacial dynamics and not near-wall turbulence generation. Mesh sensitivity studies which considered droplet size, various quantity profiles, and overall physics were carried out in [21] to show that 80 cells and 160 cells across the orifice were insufficient to resolve instabilities. The maximum $y^+$(dimensionless distance from the wall to the first cell centroid as defined in [5] ) on all walls remained $< 5$.

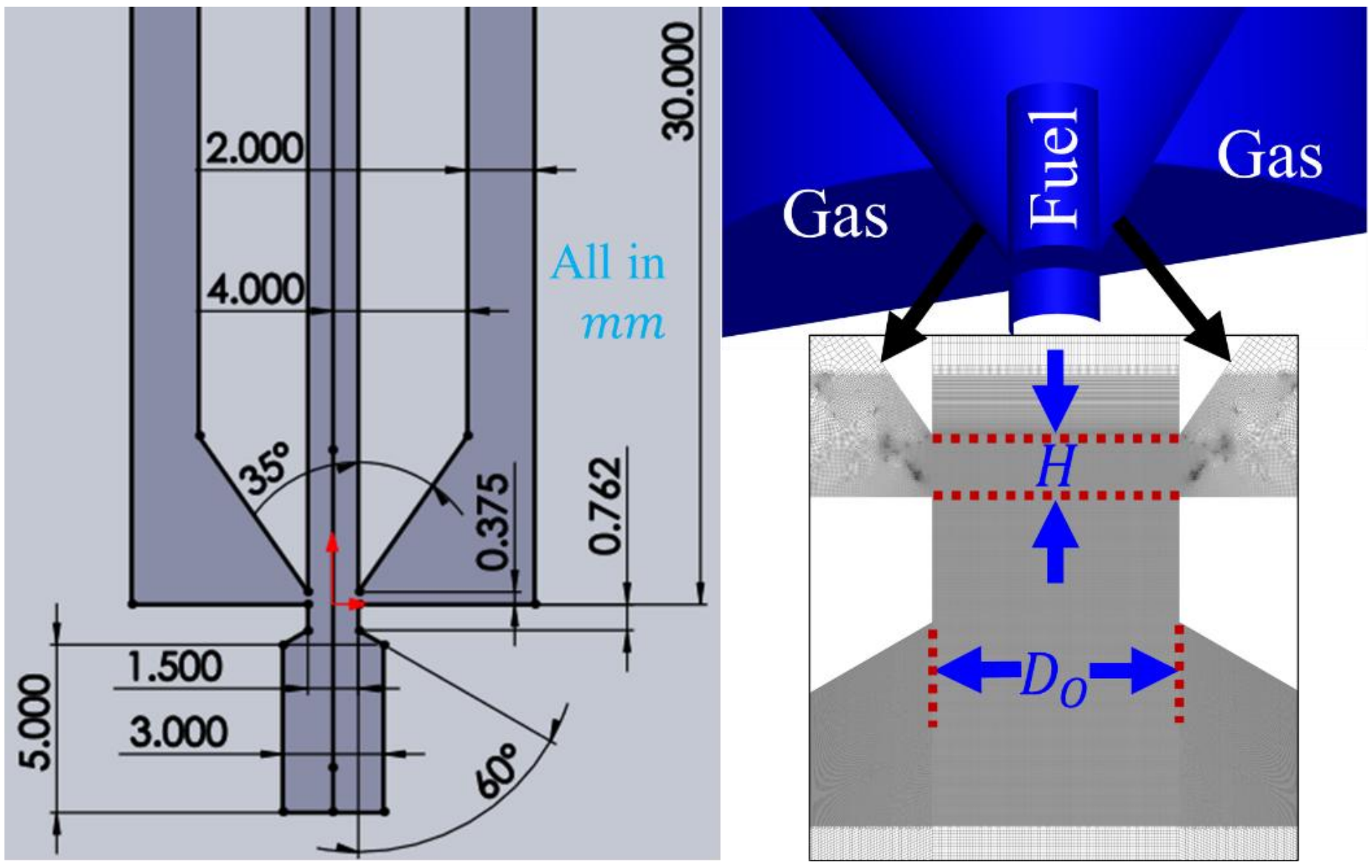

***Fig. 1*** *Nozzle dimensions (left) along with an oblique view (right) of half of the full $360°$ geometry (top) with close-up of the mesh cross-section (bottom).*

## 2.2 Governing Equations and Numerics

While the focus of this work is on incompressible flows, allowing simplifications to the physical equations, we begin the discussion by presenting a general form of the governing equations by Drew and Passman [25], where each component is homogeneous with volume fraction $\alpha_r$. Following Drew and Passman [25], the general form for the density (Equation 1) and momentum (Equation 2) evolution equations for a component are,

$$\frac{\partial \alpha_r \rho_r}{\partial t} + \nabla \cdot (\alpha_r \rho_r \boldsymbol{v_r}) = \Gamma_r \tag{1}$$

$$\frac{\partial \alpha_r \rho_r \boldsymbol{v_r}}{\partial t} + \nabla \cdot \alpha_r \rho_r \boldsymbol{v_r} \boldsymbol{v_r} = \Gamma_r \boldsymbol{v_{ri}} + \nabla \cdot (\alpha_r \boldsymbol{T}_r) + \alpha_r \rho_r \boldsymbol{b_r} + \boldsymbol{M_r} \tag{2}$$

Tensorial quantities are emboldened, and variable definitions are summarized in the Nomenclature section for the reader’s convenience. The density and velocity of component *r* are $\rho_r$ and $\mathbf{v}_{\boldsymbol{r}}$ respectively. $\Gamma_r$ is the rate of production of mass per volume term for component *r*. $\Gamma_r \mathbf{v}_{\boldsymbol{ri}}$ represents drag between component *r* and component *i*. $\boldsymbol{T}_r$ is the Cauchy stress tensor acting on component *r*, $\rho_r \boldsymbol{b_r}$ is a body force term (e.g., gravity), and $\boldsymbol{M_r}$ is a force per volume on component *r* due to interactions with other components. Based on the types of flows considered in this work, a series of simplifying assumptions will be made, eliminating some terms in Equations 1-2. The conservative form of all governing equations is presented in this paper as they will be solved using a conservative multi-phase finite volume method.

In this study, there is no fuel evaporation/condensation, $\Gamma_r = 0$, and we have a single velocity field describing the multi-component flow, so $\mathbf{v}_{\boldsymbol{r}} = \mathbf{v}_{\boldsymbol{m}}$ and $\Gamma_r \mathbf{v}_{\boldsymbol{ri}} = 0$. Thermal effects are neglected. We are evolving two immiscible phases in an incompressible flow, having components with constant densities. The mean density and viscosity are given in Equations 3 and 4 below:

$$\rho_m = \sum_{r=1}^{n} \alpha_r \rho_r \tag{3}$$

$$\mu_m = \sum_{r=1}^{n} \alpha_r (\mu_{r,Lam} + \mu_{r,Turb}) \tag{4}$$

Subscripts $Lam$ and $Turb$ refer to the laminar and turbulence viscous contributions, respectively. Note that [4] calls Equation 3 the “pseudo density”. The component volume fractions satisfy Equation 5:

$$\sum_{r=1}^{n} \alpha_r = 1 \tag{5}$$

Applying the simplifying assumptions, and using Equation 3, results in the single-fluid [26] VOF [27-29] density evolution as Equation (6),

$$\frac{\partial}{\partial t}(\rho_m) + \nabla \cdot (\rho_m \mathbf{v}_{\boldsymbol{m}}) = 0 \tag{6}$$

The mean density evolution equation can be replaced with a volume fraction evolution as Equation (7); the derivation is provided in the Appendix.

$$\frac{\partial}{\partial t}(\alpha_r) + \nabla \cdot (\alpha_r \mathbf{v}_{\boldsymbol{r}}) = 0 \tag{7}$$

Using the simplifying assumptions, the linear momentum balance (Equation 8) is:

$$\frac{\partial}{\partial t}(\rho_m \mathbf{v}_m) + \nabla \cdot (\rho_m \mathbf{v}_m \mathbf{v}_m) = \nabla \cdot [\mu_m (\nabla \mathbf{v}_m)] + (\rho_m - \rho_{ref})\boldsymbol{g} + \boldsymbol{F}_S - \nabla P \tag{8}$$

$\boldsymbol{F}_S$ is the surface tension force per volume, the subscript $ref$ indicates a reference value, and the gravitational acceleration constant is $\boldsymbol{g}$. The bulk pressure is denoted as $P$. The single-fluid approach is easily justified by the fact that the majority of computational cells are occupied by either 100% gas or 100% liquid. In those cells, Equation 8 reduces to the pure single-phase equivalent shown in Equation 9:

$$\frac{\partial}{\partial t}(\rho \mathbf{v}) + \nabla \cdot (\rho \mathbf{v}\mathbf{v}) = \nabla \cdot [\mu_{eff} (\nabla \mathbf{v})] + (\rho - \rho_{ref})\boldsymbol{g} - \nabla P \tag{9}$$

The mixture properties along with $\boldsymbol{F}_S$, the volumetric liquid-gas surface tension force computed via Equation 10, are activated only in the cells at the liquid-gas interface containing some of both the liquid and the gas.

$$\boldsymbol{F}_S = 2\sigma\kappa\rho_m \boldsymbol{n}_I \delta_I / (\rho_L + \rho_G) \tag{10}$$

The Dirac delta function $\delta_I$ is zero everywhere except at the interface where it is equal to 1. The interface normal between the liquid and gas components is $\boldsymbol{n}_I$. The liquid density is $\rho_L$ and the gas density is $\rho_G$. The radius of liquid-gas interfacial curvature $\kappa$ is given by the divergence of the interface’s unit normal vector [30] in Equation 11.

$$\kappa = \nabla \cdot \boldsymbol{n}_I \tag{11}$$

The well-posed nature of these multi-component flow equations is given in the Appendix.

Molecular viscosity values of the two phases ($\mu_{r,Lam}$) in Equation 4 are given later, but $\mu_{r,Turb}$ values are based on the well-known shear-stress transport (SST, [31]) linear edy viscosity turbulence model. Equations 12 and 13 show the transport equations for mixture turbulence kinetic energy, $k$, and mixture specific dissipation rate, $\omega$, respectively, in index summation notation. Other symbols are as follows: $G_k$ is the production of turbulence kinetic energy, $G_\omega$ is generation of $\omega$, $\theta_k$ and $\theta_\omega$ are for the effective diffusivity of $k$ and $\omega$, $Y_k$ and $Y_\omega$ represent the dissipation of $k$ and $\omega$, and $D_\omega$ is cross-diffusion. All constituent equations for production, cross-diffusion, dissipation, etc. are defined in [31].

$$\frac{\partial}{\partial t}(\rho_m k) + \frac{\partial}{\partial x_i}(\rho_m k \mathrm{v}_i) = \frac{\partial}{\partial x_j}\left(\theta_k \frac{\partial k}{\partial x_j}\right) + G_k - Y_k \tag{12}$$

$$\frac{\partial}{\partial t}(\rho_m \omega) + \frac{\partial}{\partial x_i}(\rho_m \omega \mathrm{v}_i) = \frac{\partial}{\partial x_j}\left(\theta_\omega \frac{\partial \omega}{\partial x_j}\right) + G_\omega - Y_\omega + D_\omega \tag{13}$$

The turbulent viscosity is then set by Equations 14 – 16, where $y$ is wall-normal distance and $S$ is strain rate magnitude.

$$\mu_{Turb} = \frac{\rho k}{\omega} \frac{1}{max\left[1, \frac{F_2 S}{0.31\omega}\right]} \tag{14}$$

$$F_2 = \tanh(\Phi_2^2) \tag{15}$$

$$\Phi_2 = max\left[2\frac{\sqrt{k}}{0.09\omega y}, \frac{500\mu_{Lam}}{\rho y^2 \omega}\right] \tag{16}$$

As shown in [21], despite SST’s known imperfections, it does well at producing correct droplet sizes. Finally, $\mu_{eff}$ is a sum of each phases’ laminar and turbulent contributions employed in Equation 9.

The discussion will now shift to describing the numerical methods used to solve the governing equations. The VOF framework for two immiscible fluids offers a symmetrical formulation as shown in Equations 17 and 18,

$$\alpha_L = 1 - \alpha_G \tag{17}$$

$$\nabla \alpha_L = -\nabla \alpha_G \tag{18}$$

The interface normal (Equation 19) is calculated using gradients of the scalar volume fraction field,

$$\boldsymbol{n}_I = \nabla \alpha_L / |\nabla \alpha_L| \tag{19}$$

Likewise, the curvature of the interface is calculated using the scalar volume fraction field. Characteristic of the VOF approach is to solve the liquid phase mass balance (Equation 20) numerically via Equation 21, where $\Delta t$ is the current time-step, superscript $q$ denotes the time step level, $\forall =$ cell volume, and the subscript $cf$ refers to values at the faces of a cell.

$$\frac{\partial \alpha_L}{\partial t} + \nabla \cdot (\alpha_L \mathbf{v}_m) = 0 \tag{20}$$

$$\left(\alpha_L^{q+1} - \alpha_L^q\right)\forall = -\Delta t \sum_{cf}\left(U_{cf}^q \alpha_{L,cf}^q\right) = -\sum_{cf}\left(V_{cf}^q \alpha_{L,cf}^q\right) \tag{21}$$

In the standard finite volume scheme, the volume flux rate through a face is based on the normal velocity $U_{cf}^{q} = \mathbf{v}_{cf} \cdot \boldsymbol{n}_{cf}^{q} A_{cf}^{q}$, where $\boldsymbol{n}_{cf}^{q} A_{cf}^{q}$ is the product of the cell surface normal and surface area. However, in this work, we compute the volume flux, $V_{cf}^{q}$, which is governed by the SGS air-biofuel interface position relative to the cell centroid and which is explicitly calculated and approximated as a plane using “piecewise linear interface construction” (PLIC) [32, 33]. The remaining $\alpha_L$ in each cell is finally calculated based on the flux balance from the previous time-step. The PLIC scheme is up to second-order accurate, and the curvature is first-order accurate. More details on PLIC are given in the Appendix.

Finite volume methods exist to accurately and robustly solve the incompressible Navier-Stoke equations. Finite volume schemes evolve cell averages as a function of surface fluxes and volumetric sources; thus, the cell is the control volume used to solve the governing equations. A finite volume formulation is derived by integrating the governing equation over a cell of the mesh and then leveraging the divergence theorem to generate surface fluxes on the cell faces. A discrete form of the governing equation comes from replacing the surface integrals with summation over the cell faces and factoring out the cell averages from volume integrals. Taking the momentum equation as the example, the discrete form is given in Equation 22:

$$
\begin{aligned}
&\frac{\partial}{\partial t}(\rho_m \mathbf{v}_m)\forall = \\
&\quad -\sum_{cf}\left(\mathbf{n}_{cf} \cdot \rho_m \mathbf{v}_{cf}\mathbf{v}_{cf} A_{cf}\right) + \sum_{cf}\left(\mathbf{n}_{cf} \cdot \mu_{cf}\left(\nabla \mathbf{v}_{cf}\right) A_{cf}\right) - \sum_{cf}\left(\mathbf{n}_{cf} P_{cf} A_{cf}\right) + \left(\rho_m - \rho_{ref}\right)\boldsymbol{g}\forall
\end{aligned}
\tag{22}
$$

The cell volume is $\forall$ and the variables on the cell faces are denoted with subscripts cf.

Similar to [34], the double precision segregated commercial CFD solver ANSYS Fluent 2022 R1 was used to solve the given conservation equations along with Newton’s law of Lagrangian motion for the converted droplets. Note that converted droplets move at the same speed as the continuous phase, which is consistent with the high drag limit scenario imposed by VOF. Details on the solver, numerics, validation, and sensitivity analysis are given in past works [5, 21, 35] and more uses shown in [22, 36-38], but they will be summarized here for the reader’s convenience. Pressure discretization is addressed using “PREssure STaggering Option” [39], second order upwind for momentum [40], and first order upwind for turbulence quantities and time. A continuum surface force takes into account the effect of interfacial curvature on the local mixture pressure field, and wall-adhesion is used to find the dynamic contact line around the biofuel meniscus; this method by [41] converts the surface force associated with surface tension normal stress discontinuity (pressure jump) to a volume force (momentum source term) on fluid elements lying within a finite thickness. Wall-adhesion is implemented as a dynamic boundary condition, resulting in the adjustment of the curvature of the surface near the wall. Instead of imposing this boundary condition at the wall itself, the contact angle between the fluid and the wall is used to adjust the surface normal in cells near the wall. Pressure-velocity coupling was treated with the “pressure-implicit with splitting of operators” [42] method, and an implicit body force was employed to help maintain stability in the momentum equation. To enforce a divergence free velocity field, the pressure projection approach is used [43]. With this approach, the continuity and momentum equation are used to derive an ancillary pressure equation, where the resulting pressure field ensures the velocity field is divergence free. The governing equations and pressure equation are solved iteratively until the solution reaches convergence. A convective Courant number (CN) (which scales with grid spacing $\Delta x$) of <0.5 is maintained with an adaptive time-stepping algorithm allowing a maximum of 7 iterations per time step. Typical time-step (TS) sizes were $O(1x10^{-8}$ s) which is about $1/1000^{th}$ of a wave timescale. Important to note is that the aforementioned conservation equations have diffusive terms, and diffusion-controlled processes have a more stringent TS size requirement scaling with $\Delta x^2$. At the same time, [21] demonstrated that, with two successive grid refinement steps, the adaptive TS size routine produced approximately the same temporal Coefficient of Variation (COV). Also, the convective CN remained linear with $\Delta x$. Though convective CN is linear in $\Delta x$, the resulting simulation peak velocities in the smallest cells are not necessarily so. The fact that they were not a function of TS size is noteworthy. Neither of these, alone, is rigorous evidence of a TS-insensitive solution. However, the existence of both indicates that the primary oscillatory physics are sufficiently resolved with a TS size on the order of $1/1000^{th}$ of a wave timescale. Objectively speaking, if one were to resolve a sine wave with 1000 temporal increments, it would give the impression of a “resolved” wave. This combination of approaches has been extensively validated and used in past works of the author. See the Appendix for additional information.

More sensitivity analyses and details on VOF-DPM conversion can be found in [21], but generally speaking, three criteria were considered locally and dynamically by the solver before converting the SGS biofuel contiguous phase into SGS particles in any given cell. First, contiguous “lumps” of biofuel were earmarked and must be in a certain diameter range. Next, these lumps must have met two independent asphericity criteria based on lump geometry; the premise is that SGS droplets are likely only spherical. Once the VOF interfacial region was converted to DPM in the appropriate cells at the proper times, a spherical drag coefficient was used, and there was no lift consideration and no stochastic interactions with the continuous phase turbulence. Converted droplets follow Newtons law of motion shown in Equation 23, where $m_d$ is the mass of a droplet, $\boldsymbol{\Lambda}_d$ is droplet acceleration, and $\boldsymbol{F}_d$ is the drag force acting on the droplet from the continuous phase.

$$m_d \boldsymbol{\Lambda}_d = \boldsymbol{F}_d \tag{23}$$

Drag coefficient is locally computed via the Morsi and Alexander [44] method. Note that Equation 9 gets an additional term (-$\boldsymbol{F}_d$) in the cells where there is only the continuous gas phase and the converted droplets; the addition of that term changes nothing about the well-posedness of our equations discussed in the Appendix. Droplet motion calculations were updated every 10 flow TS. Secondary droplet breakup models were ignored, along with coalescence.

The basis for boundary conditions and properties is [18]. Ambient air and fuel CFD “mass flow” inlets were each $\dot{m}_G = \dot{m}_L = 1.7x10^{-4}\ kg/s$. Fuel was fed as laminar with a prescribed analytical parabolic profile. With the feed $Ma$ being relatively low, the flow was taken as isothermal with an air density set to ambient. Air was injected with a moderate amount of turbulence intensity $(5\%)$, and that value was unknown in the experiment. However, the CFD air feed annulus was quite long ($\sim 15:1$ aspect ratio) to allow the air flow to naturally develop and mitigate uncertainty. The model “outlet” was created to be a “pressure-outlet” at atmospheric pressure. $\rho_L$ was a constant $807\ kg/m^3$, $\mu_L$ was a constant $8.0\ mm^2/s$, and $\sigma$ was a constant $0.026\ N/m$. Air density was set by the ideal gas relation, and all walls were no-slip. Resulting guiding dimensionless numbers are $We = 18$, $Re = 310$, $Oh = 0.18$, gas-liquid momentum ratio $= 690$, Mach number $Ma = U/c = 0.23$ (where $c$ is the sound speed), and $St$ is to be discussed in detail later. If $l = D_O$, then $We = 450$, $Re = 7{,}600$, $Oh = 0.036$, and $St \sim 6x10^{-3}$; $Ma$ and gas-liquid momentum ratio do not depend on our choice of $l$. All values of $U$ in these expressions are area-averaged based on the previously defined $A$ where the phases first meet. Our liquid-gas viscosity ratio is $\theta = 350$, which is more than an order of magnitude higher than that of [23]. It should be noted here that fuels are often non-Newtonian [35, 45], but the C-3 used for this study is not.

To assess flow metrics in any globally unstable flowfield, the assurance of a quasi-steady-state flowfield is essential as is discussed and demonstrated in [21]. The criticality of data collection time sufficiency is discussed more generally in [46] and for this problem in [21]. When a multitude of important metrics reached statistically stationary values, the flow was considered to be quasi-steady-state. Time-averaged (TA) statistics were collected only after quasi-steady-state was reached. The computational run rate of this model was typically $8.0x10^{-5}$ seconds of flow time per day of compute time on $600$ AMD Epyc 7003X-series (also known as “Milan X”) cores, which translates to a total of $O(10^6)$ core-hours, or $\sim 4$ calendar months, for this simulation.

# 3. RESULTS AND DISCUSSION

## 3.1 Meniscus Dynamics and the Undulation Part of “Flow-Undulating-Mixing-Swirling”

Instantaneous normalized velocity magnitude ($u/U_{B,O}$, where $U_{B,O}$ is the area-averaged mixture bulk velocity in the nozzle orifice) on a randomly sampled flowfield along the nozzle center plane, looking perpendicular to the fuel jet, is provided in Fig. 2. Along with velocity, one will note a series of horizontal dotted lines representing cross-cutting planes over which various data sets are sampled for future discussions. Tiered planar spacings (more concentrated within the dynamic meniscus region) are indicated on the right. The fourth plane ($y/D_O = -0.25$) is placed at the uppermost annular edge of the radial gas entry, the seventh plane ($y/D_O = 0$) is at the beginning of the mixture orifice (or, the lowermost annular edge of the radial gas entry), and the tenth plane ($y/D_O = 0.5$, not $y = 5\ mm$) is the orifice exit before the nozzle exit diverging section. In addition to data sampling at these planes, links to animations which cover some (but not the entire) CFD run time will be provided for most figures either within their captions or listed as Supplemental Material at the end.

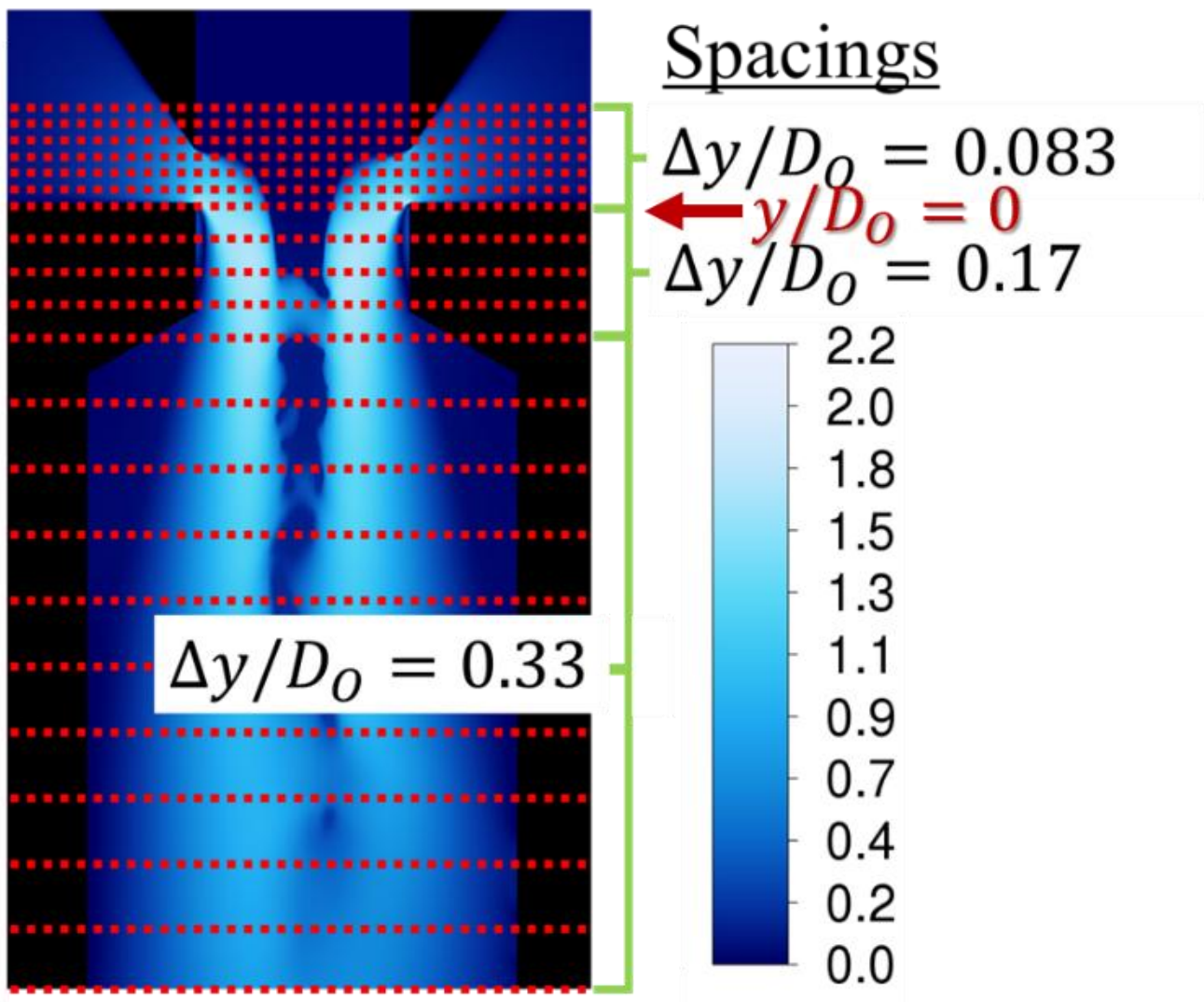

***Fig. 2*** *Randomly sampled instantaneous contour plot of normalized velocity magnitude on nozzle center plane with superimposed dotted lines to represent the various slices over which data are taken.*

Fig. 3 shows a closeup of the same velocity contour, same color map as Fig. 2, with an emphasis on some important features of the flowfield. Note that, in neither of these figures, has the phase distribution been addressed. The first item noticed is the obvious inability of the radially inflowing air to negotiate the turn down into the orifice region, producing boundary layer separation (BLS) and the associated Kelvin Helmholtz instabilities (KHI). While the jagged red lines highlighting the shear layer interfaces are only included for the right, they exist all the way around the nozzle azimuthal dimension. A sketched curved line is included to illustrate the undulation/whipping motion (though not necessarily evident in this still image) of the focused and breaking fuel jet. A CFD animation of this view and data is linked in the caption. An important system time scale to be used throughout this paper to normalize solution time, or flow time, is the wave time (WT) which is characteristic of the time required for a radially aimed pocket of air to cross the surface of the meniscus and stagnate against other injected air. For the simulated scenario here, $WT = r_L/U_G = 9.21x10^{-6}\ s$, which equates to a frequency of $1.09x10^5\ Hz$. This is for the primary radial waves, and other waves will be identified.

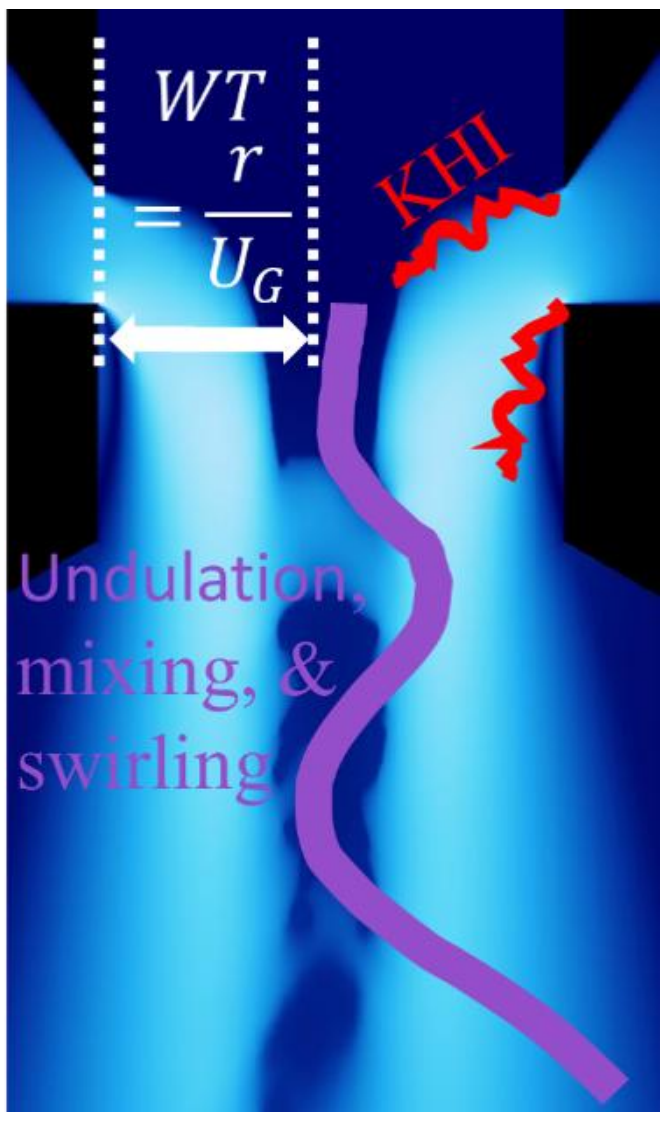

***Fig. 3*** *Randomly sampled instantaneous contour plot of normalized velocity magnitude close-up on the nozzle center plane; a CFD animation of normalized velocity is available here.*

Discussions of meniscus dynamics begin with Fig. 4 which depicts four sequential randomly sampled instantaneous contour plots of biofuel (blue=biofuel; air = white) along the nozzle center plane. Note that all biofuel contours throughout this paper are comprised of the VOF phase of the fuel only, before it is converted into DPM. More discussion on DPM conversion was discussed in our validation effort [21]. Even though this is only a 2-D image, it is clear that the meniscus (only annotated in the far-left image) has strong azimuthal variation. In the first image, the surface waves are seen moving radially inward from both sides with the largest, crested wave on the left. By the far right, that crested wave has fully collapsed, and a large disintegrating wave with a thinned ligament is seen on the right. Like reference [19], there is minimal bubble penetration back into the gas stream. An animation of the undulating biofuel volume fraction, viewing from the side, is linked in the caption. The animation shows occasional air bubbles entrained in the thinning ligaments as waves collapse onto the meniscus, capturing pockets of air.

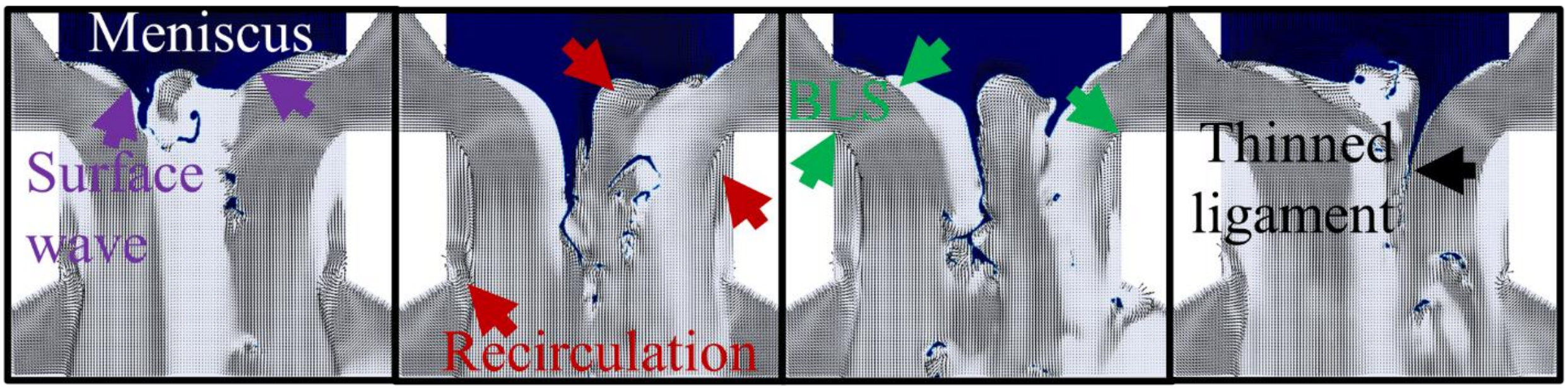

***Fig. 4*** *Randomly sampled instantaneous contours of pre-converted biofuel volume fraction on the nozzle center plane; an animation of the biofuel volume fraction can be found here.*

Not only are there obvious large waves, compared to the length scale of the meniscus, but there are also long, stretched air filaments pulled down into the focused fuel jet. Focusing air creates a wide distribution of thin films of biofuel which are easily disrupted by downstream instabilities. Consequently, the nozzle experiences both a flow-focused and a flow-blurring component. Thin filaments of air dispersed throughout the focused jet is not necessarily part of flow-focusing atomization. Likewise, a whipping somewhat coherent liquid jet is not always characteristics of flow-blurring atomization. These two features place this flow and geometry scenario in the in-between regime. The interaction of the film marked in Fig. 4 with surface waves is particularly important for the frequency response of the system and will be revisited later.

Another important feature in Fig. 4 is the backdrop of mixture velocity vectors in the form of black arrows. They are uniformly scaled to some arbitrary value on an arbitrary uniform mesh (coarser than the actual solution mesh) only for visualization purposes. Three recirculation regions are annotated in the second frame, but they are prevalent in the other frames as well. The BLS and subsequent recirculation further reduces the area for gas flow, producing a vena contracta, and further shearing the thinned biofuel ligaments. Later plots of velocity versus axial distance will affirm the presence of the vena contracta.

A closer look at the cross-section of the meniscus is provided in Fig. 5. Therein are six randomly sampled instantaneous contour plots of biofuel (air is white) on the $4^{th}$ cross-cutting sampling plane ($y/D_O = -0.25$) illustrated in Fig. 2. The view is from the top of the nozzle looking directly along the nozzle axis. Note that the figure caption includes a link to an animation of the features represented in each frame. During most of the flowtime, this cross-section is mostly covered by liquid with air crowding in as it attempts to negotiate a common path with the liquid. The gas rarely takes on an annular flow pattern even though it is fed axisymmetrically in annular form. It tends to gather in gas-rich areas, causing surface waves to be shown later. Occasionally, the gas stream gets isolated in the liquid in the form of a gas jet (into the page) or a bubble. Since those cannot be distinguished in 2D, the isolated gas sections are labeled as only bubbles in Fig. 5.

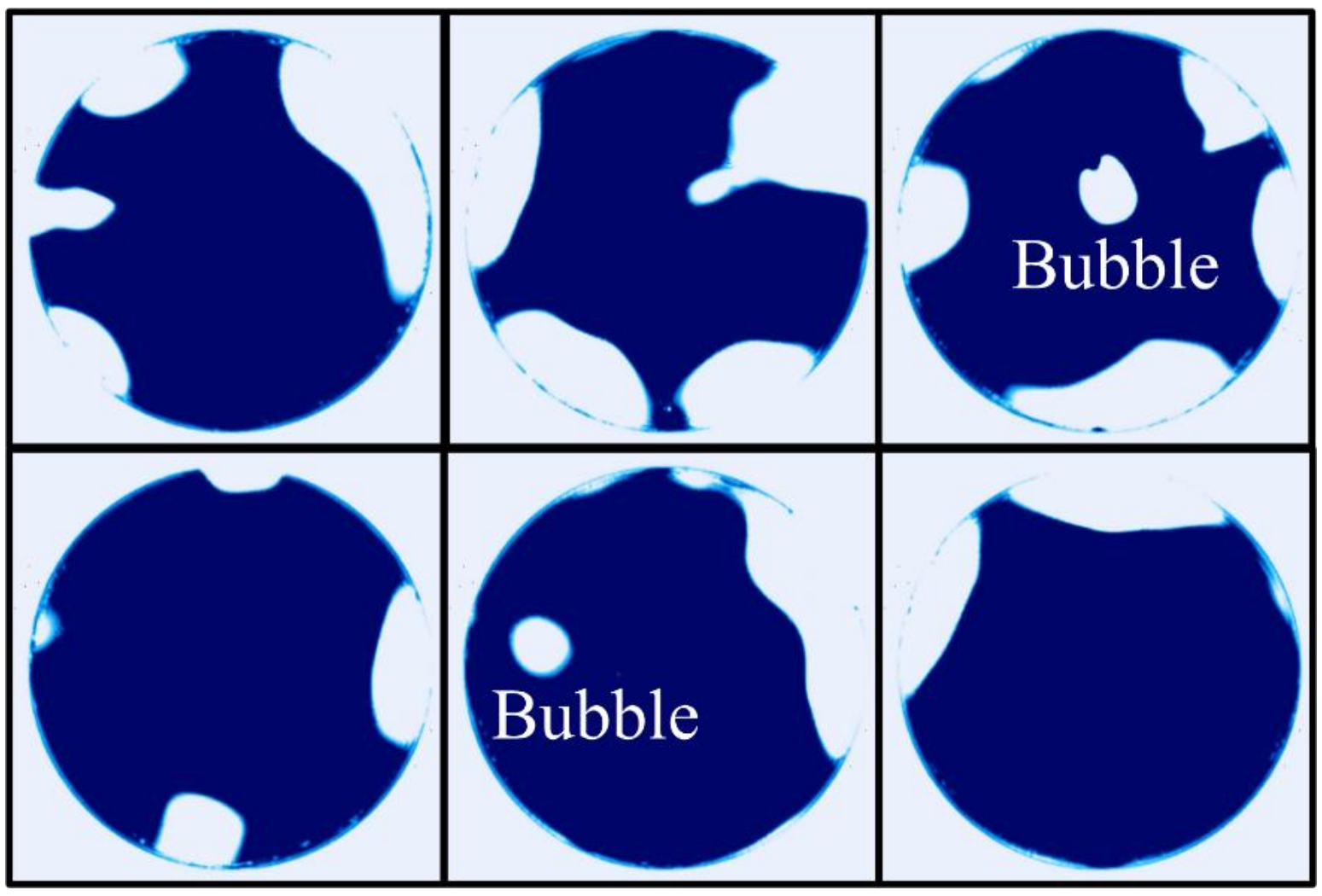

***Fig. 5*** *Randomly sampled instantaneous contours of pre-converted biofuel volume fraction on the $4^{th}$ cross-cutting sampling plane ($y/D_O = -0.25$); an animation can be found here.*

More insights are gained by viewing a 3D iso-surface of the pre-converted biofuel, looking from the side, in Fig. 6. Six random instantaneous images are included to demonstrate various states of the surface. Some of the foregoing discussion is facilitated by viewing the animation linked in the caption, as not all of the surface movement is evident from the still images. Waves travel in all three directions as the gas attempts to make space for itself in response to its own internal pressure gradients; examples are marked in only one frame. Air attempts to puncture biofuel radially, but the biofuel resists by surface tension and viscosity. This forms the primary waves moving radially inward. Air is successful at creating vertical ditches, or channels, in the central biofuel jet. Biofuel then wraps around those air channels, forming twisted filaments of biofuel which become subject to shear and further instabilities. The helical motion of the biofuel spilling over into the channels (select examples are annotated by red arrows in Fig. 6) is a result of reorientation of the biofuel’s vorticity which was created as it flowed in the inlet center pipe and creates secondary waves in the azimuthal direction. Some of the emerging biofuel strands merge to form larger blobs, while others break early and throw droplets inward. As with Fig. 5, it becomes more evident that the primary surface waves are large compared with the meniscus and that the surface waves are strongly variant in the azimuthal dimension.

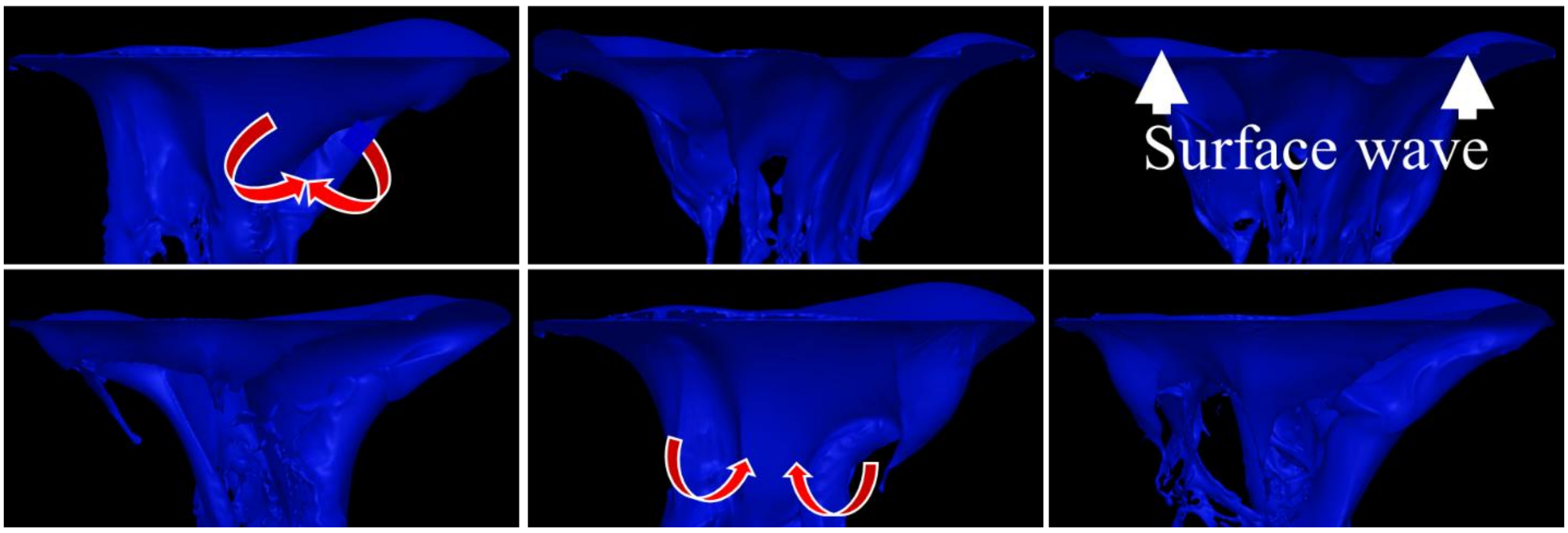

***Fig. 6**; A close-up of the instantaneous meniscus, viewing from the side, where blue represents an iso-surface of biofuel in the VOF state; an animation can be found here.*

From underneath the meniscus on the air side, the various families of surface waves are evident in Fig. 7 containing six random snapshots of the flowfield. Most of the energy around the outer periphery of the interface produces radial waves which focus the biofuel jet. The green arrows in the first frame mark two exemplifying secondary axial waves on the biofuel surface, and a red arrow on the second frame points to a secondary azimuthal wave. For the azimuthal wave, two other interesting phenomena occur. First, the annotated azimuthal wave is curling backward on itself at the white arrow and releasing relatively small droplets as air is leaving the channel moving radially outward. Down and to the left of the white arrow, something similar is occurring on a nearby cresting wave where the second atomization phenomenon exists; the two backward-curling azimuthal waves meet and sling droplets towards one another.

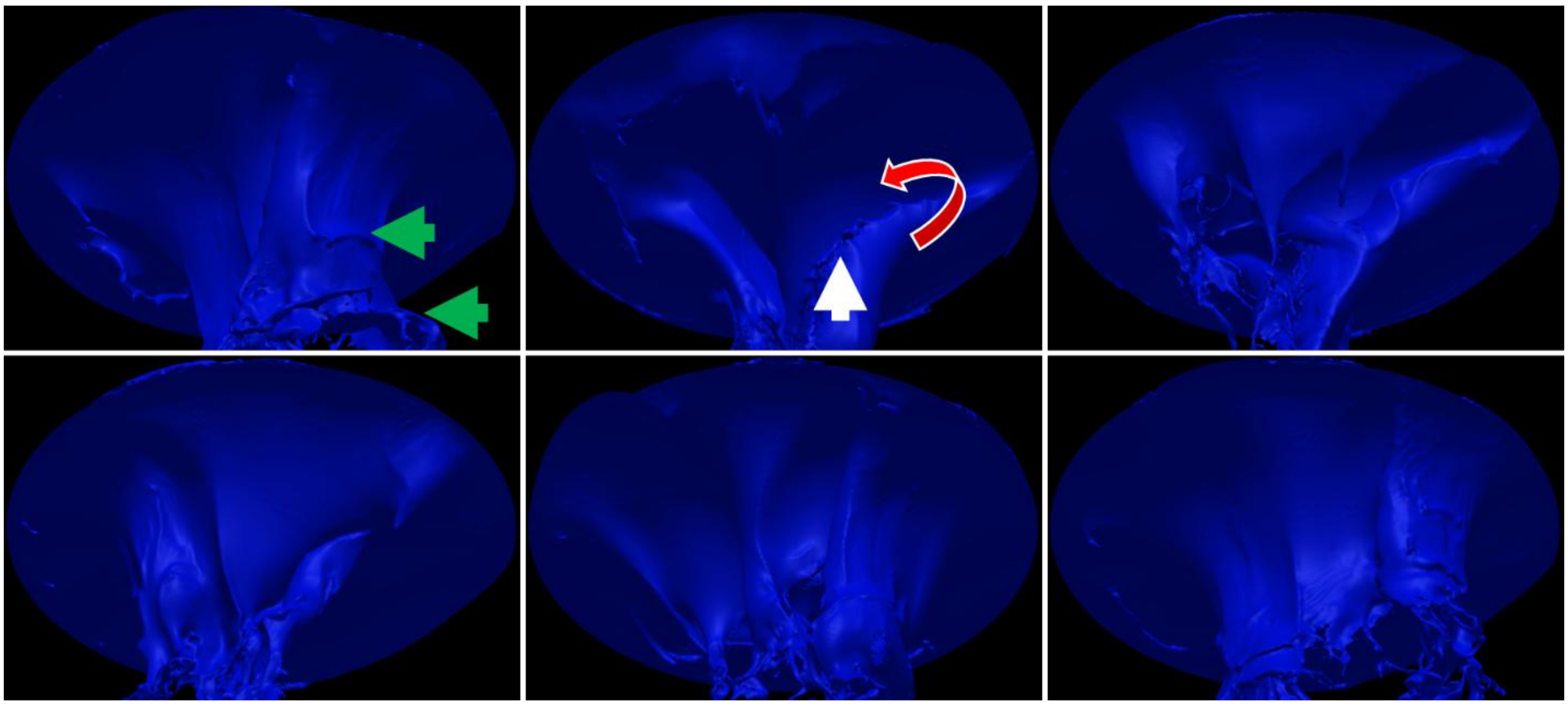

***Fig. 7**; The same iso-surface but an oblique view from the air side of the meniscus. Exemplary secondary axial and azimuthal waves are marked; an animation can be found here.*

When viewing time sequences of these images, it becomes apparent that the wave motion is tied to the instantaneous “dance” style of the focused fuel jet. Only to facilitate the discussion, we assume just for a moment that the waves are azimuthally uniform and azimuthally synchronous. Sometimes, the waves are more uniform and sync up around the meniscus. When this occurs, there seems to be episodes of wave-building (where air enters and first touches the meniscus) and then wave-crashing (where the wave finally collapses onto the central fuel stream). Wave-crashing produces more of a bulk core disintegration across its entirety due to the large entrained super-surface bubbles that get entrapped in the fuel jet. The gulping occurs when the thinned ligament marked in Fig. 4 ruptures during wave-crashing. Since a substantial cross-section of the jet becomes air, it cannot remain intact in the presence of the downstream undulation instability. Wave-building, on the other hand, exhibited intact core whipping, closer to that pictured in Fig. 4 allowed by thin sub-surface air filaments. What ends up happening is that the undulation sequence is comprised of a few whips following by a bulk fuel jet rupture, repeating with the wave cycle. Also, the nonuniformity of the shear-induced radially converging surface waves renders 2-D modeling useless. For the waves to be 2-D, they would need to be azimuthally uniform and of low curvature. Neither are true. These are the reasons why our prior validation work demonstrated the need for a full 360° model.

We begin studying the time domain in Fig. 8 for the cross-flow mixture velocity ($z$-component, normalized by the mixture bulk area-averaged velocity in the orifice) at the atomizer centerline on the $2^{nd}$ cross-cutting plane down from the top, up close to the meniscus, shown in Fig. 2 at $y/D_O = -0.42$. On the left of the image is the instantaneous result over the last $\sim 340\ WT$, while the right shows the cumulative TA over this same timeframe. Note that the timeframe of data collection is the *most recent* time and not global time; the model had reached quasi-steady-state behavior long before the data shown here were collected. The same ordinate is shared by both images, which is why it is shown only in the center, however, over different ranges. Future figures will be constructed likewise. It is apparent that the undulation occurs at relatively high time scales with a period of maybe $60\ WT$. The signal oscillates about zero, as the centerline $z$-velocity should, and the cumulative TA illustrates that the mean will approach zero given enough time. At this oscillation frequency, $340\ WT$ is not enough TA time (though the relative departure from zero is small) for this to occur. Additional discussion on data stream convergence is given in [21].

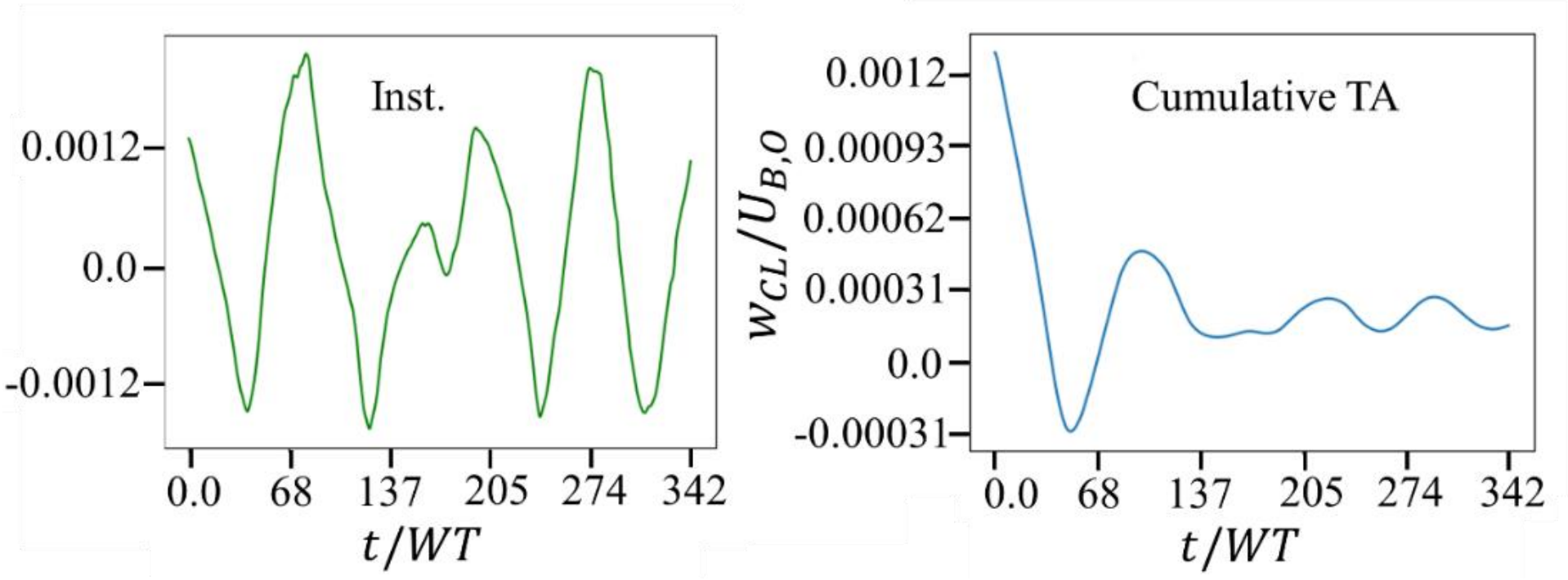

***Fig. 8*** *Cross-flowing velocity (z-component) at the nozzle centerline versus normalized time (the most recent) on a cross-cutting plane at* $y/D_O = -0.42$.

In like manner to Fig. 8, cross-flow at the atomizer centerline on the $8^{th}$ cross-cutting plane down from the top shown in Fig. 2 at $y/D_O = 0.17$ is depicted in Fig. 9. The velocity therein is quite different than what was presented earlier. The overall undulating timescale provides the signal backbone, but local fluctuations at much shorter timescales produce noise in the data. Not only is the signal shape different than with Fig. 8, but the absolute values are three orders of magnitude larger since the air jet is now amplifying the meniscus undulation that began upstream of this region. Again, the cumulative TA takes more time than allotted in this figure to completely stabilize, but the deviation from zero is minor.

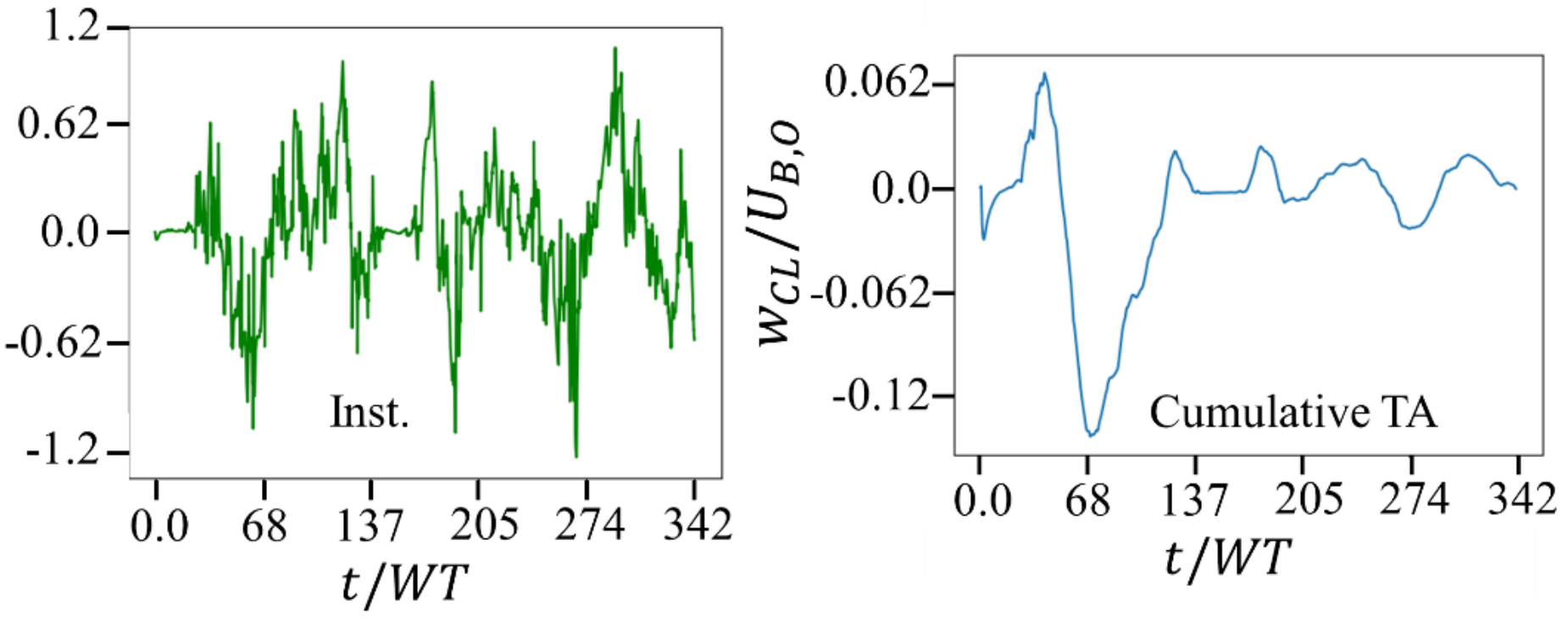

***Fig. 9;*** *Cross-flowing velocity (z-component) at the nozzle centerline versus normalized time (the most recent) on a cross-cutting plane at* $y/D_O = 0.17$.

Farther downstream, at $y/D_O = 2.0$, lies the undulating velocity shown in Fig. 10. Velocity magnitudes have been cut by a factor of $\sim 3$ relative to those in Fig. 9, and the temporal signal looks more like white noise due to the decohesion of the central undulating pre-converted biofuel phase.

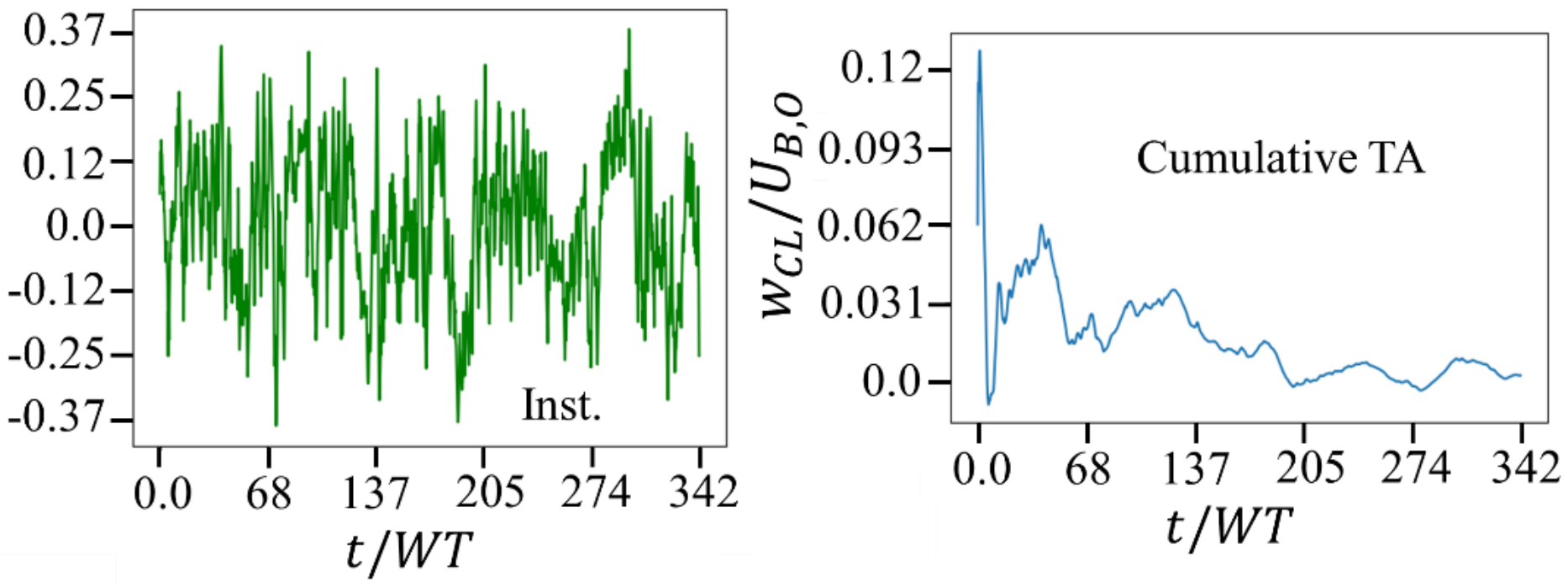

***Fig. 10*** *Cross-flowing velocity (z-component) at the nozzle centerline versus normalized time (the most recent) on a cross-cutting plane at* $y/D_O = 2.0$.

Discussion thus far has been on select cross-cutting planes, but now attention is turned to axial distribution across all the cross-cutting planes (those shown in Fig. 2) of the three velocity components. Upcoming Figs. 11-13 will feature the centerline $x$, $y$, and $z$ components of velocity, respectively. In each figure, the left image conveys both the TA velocity components and their temporal standard deviations (of the normalized signal, dimensionless) versus dimensionless height for the most recent $480\ WT$ of accumulated data; both of these can be accomplished with a single ordinate axis. The right images, however, involve the dominant velocity component frequency from an FFT analysis and its amplitude on two ordinates; the left ordinate is for the frequency peak (in terms of the $St$) and the right for the amplitude of that peak.

In the case of the $u$ (Fig. 11) the peak temporal standard deviation is $0.35$ at $y/D_O = 0.17$, which is the location where the transient signal of the centerline $z$-velocity is conveyed in Fig. 10. Up near the meniscus, the SD is close to zero, and after the peak it asymptotes to $\sim 0.1$ moving down the atomization region. Mean $u$, which should be zero across the entire atomization centerline, is the most difficult to converge at the most energetic location; it has a peak value of $0.04$ at $y/D_O = 0.17$. Though the mean is not perfectly $0.0$ after $480\ WT$ of accumulated data, the deviation is relatively small. The dominant frequency, on the other hand, shows a relatively flat behavior of $St \sim 0.01$, which is $O(1000)Hz$ along the atomization axis and then climbs near the domain exit to $St \sim 0.1$. Amplitudes of that peak frequency reach a maximum of $18$ at $y/D_O = 0.17$ and then asymptote to $\sim 2$.

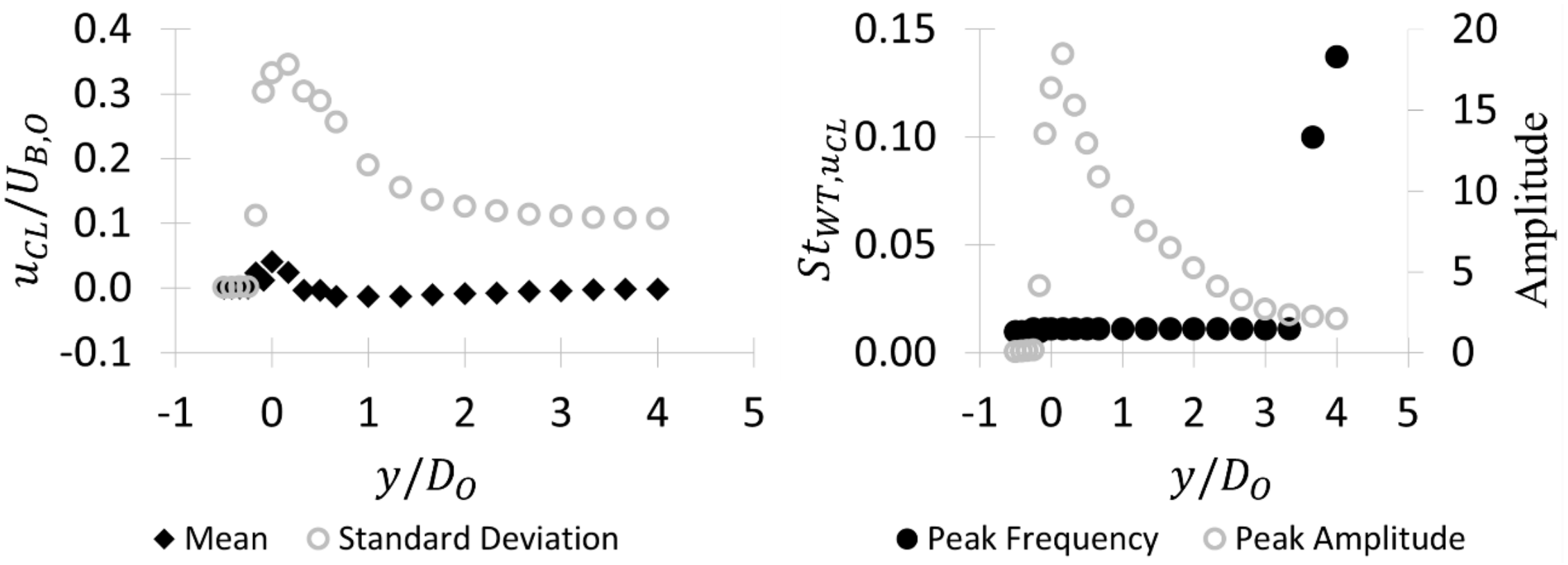

***Fig. 11; (Left)*** *TA and temporal standard deviation of normalized centerline $x$-velocity for all sampling planes shown in Fig. 2.* ***(Right)*** *FFT results of the same information.*

Fig. 12 hosts the same information as Fig. 11 but for the $y$ component of velocity. Unlike $u$ and $w$, axial velocity $v$ should not have a TA magnitude value of exactly zero anywhere along the atomization axis. The mean peaks at $1.6$ for $2 < y/D_O < 3$, while the peak temporal standard deviation is $0.6$ at $y/D_O = 0.33$. A temporal standard deviation peak moving downstream indicates that the lateral energy focused at $y/D_O = 0.17$ is transferred to axial energy later in the flow path by the focusing effect of the high-velocity gas feed. The right side of Fig. 12 shows that the axial variation in dominant frequency of $v$ is not as clean as that of $u$. A $St{\sim}0.02$, which is $\sim 2000\ Hz$ is relatively consistent along the atomization axis, but there is local variation of $\pm{\sim}2x$ towards the end. Clearly, the peak frequency from an FFT analysis on a noisy signal can be a sensitive measure. Those peak frequency amplitudes reach $20$ at $y/D_O = 0.33$ (where the temporal standard deviation peaks) and then asymptote to $\sim 7$.

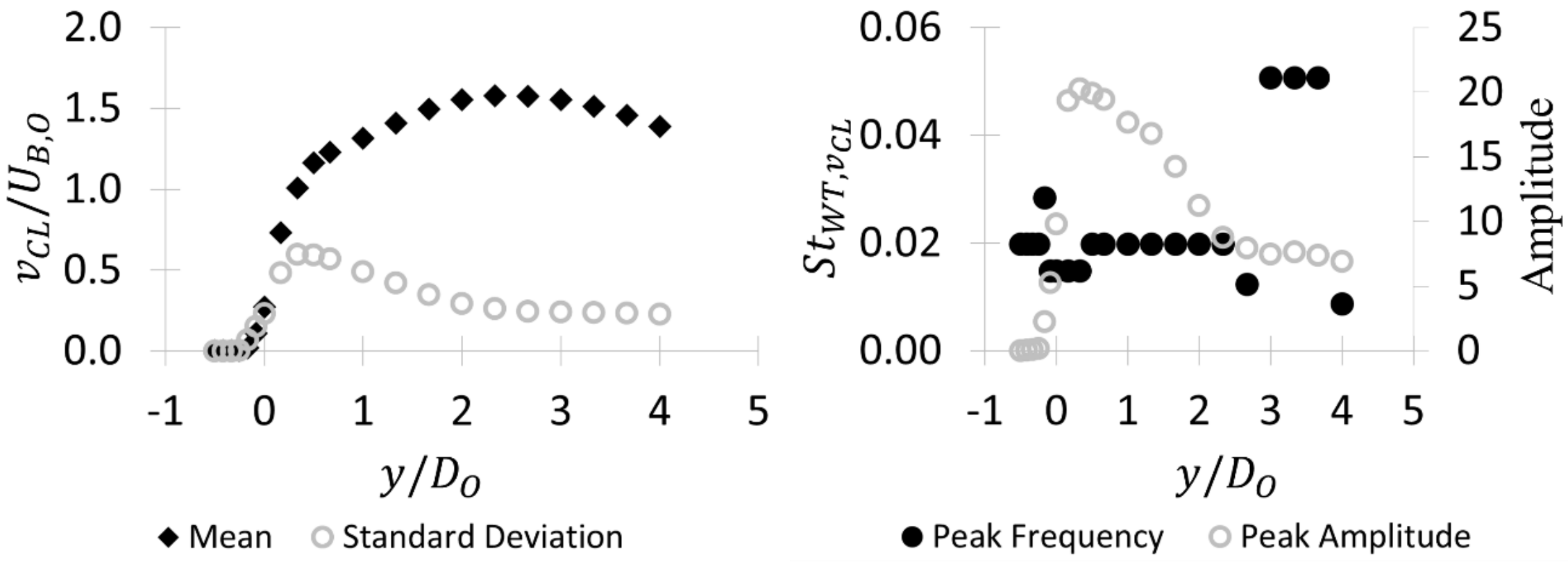

***Fig. 12; (Left)*** *TA and temporal standard deviation of normalized centerline $y$-velocity for all sampling planes shown in Fig. 2.* ***(Right)*** *FFT results of the same information.*

The $z$-component of velocity axial slice measures are provided in Fig. 13. It is expected and verified that the behavior of $w$ should approximately match that of $u$. The primary difference in the left image is that, in more slowly undulating regions near the orifice, the $w$ TA drops below zero to $-0.05$ in the most energetic region. The negative value is indicative of the fact that the slowly oscillating signal started at negative values (for this time frame of data accumulation) before swinging to positive values. FFT results from $w$ do not deviate from those of $u$ enough to warrant further discussion, and, just like with $u$ and $v$, fluctuations are less near the meniscus.

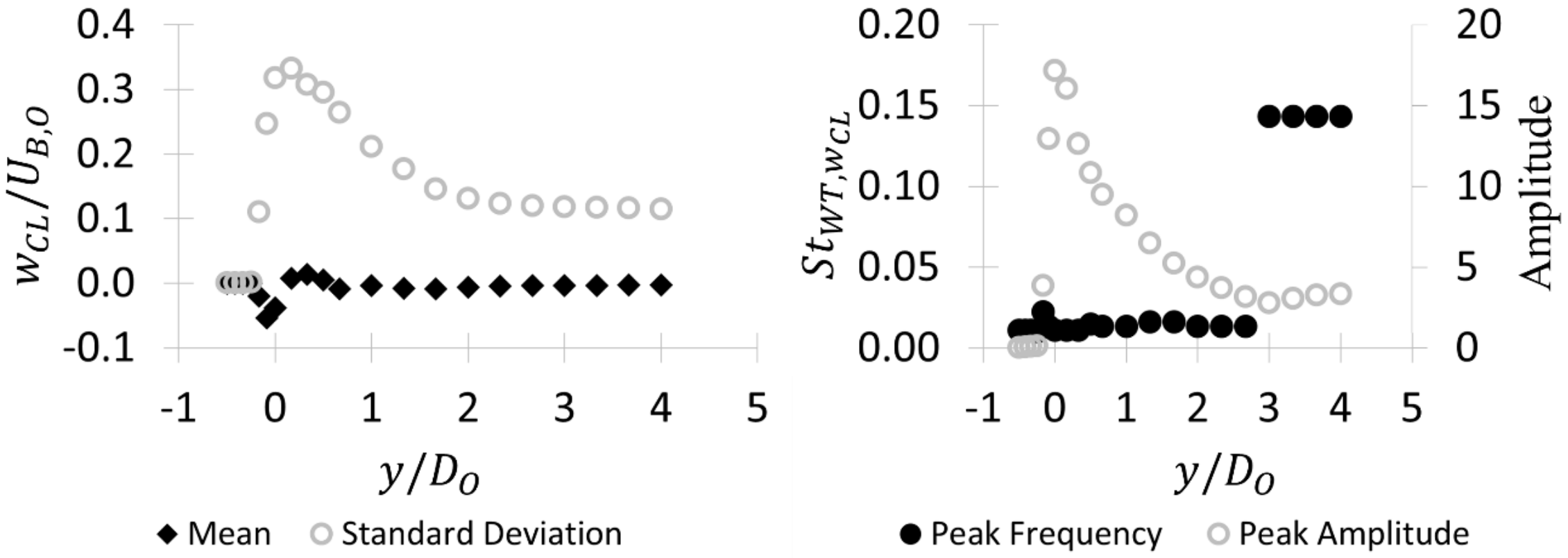

***Fig. 13; (Left)*** *TA and temporal standard deviation of normalized centerline* $z$*-velocity for all sampling planes shown in Fig. 2.* ***(Right)*** *FFT results of the same information.*

In the context of the similarities between cross-flow velocity components $u$ and $w$, the correlation coefficient between the two centerline velocities signals was computed as described in [38, 46] to assess the level of correlated cross-axis motion versus height. Briefly, each centerline velocity data stream (e.g. Fig. 8) was perfectly aligned with the other one in time sequence, and the correlation coefficient was computed. Then, assuming that the ideal correlation between the two cross-flow velocity components did not occur at perfect temporal alignment, one data stream was shifted relative to the other by one TS. Next, that new coefficient at the shifted time was computed. This continued until the coefficients were calculated at all available time shifts. Finally, the optimum time shifts and correlations were plotted versus axial distance in Fig. 14. In other words, the individual time shifts (Fig. 14, left) which produced the highest cross-correlation coefficient (Fig. 14, right) at each plane were computed. Evidently, other than the noisy results inside the nozzle, the typical time interval between $x - z$ correlated events is $\sim 40\ WT$ throughout the upper half of the spray region and then upwards close to $100\ WT$ in the lower half. The correlations at peak time shift were above 80% through much of the spray region, tapering off towards the end of the model.

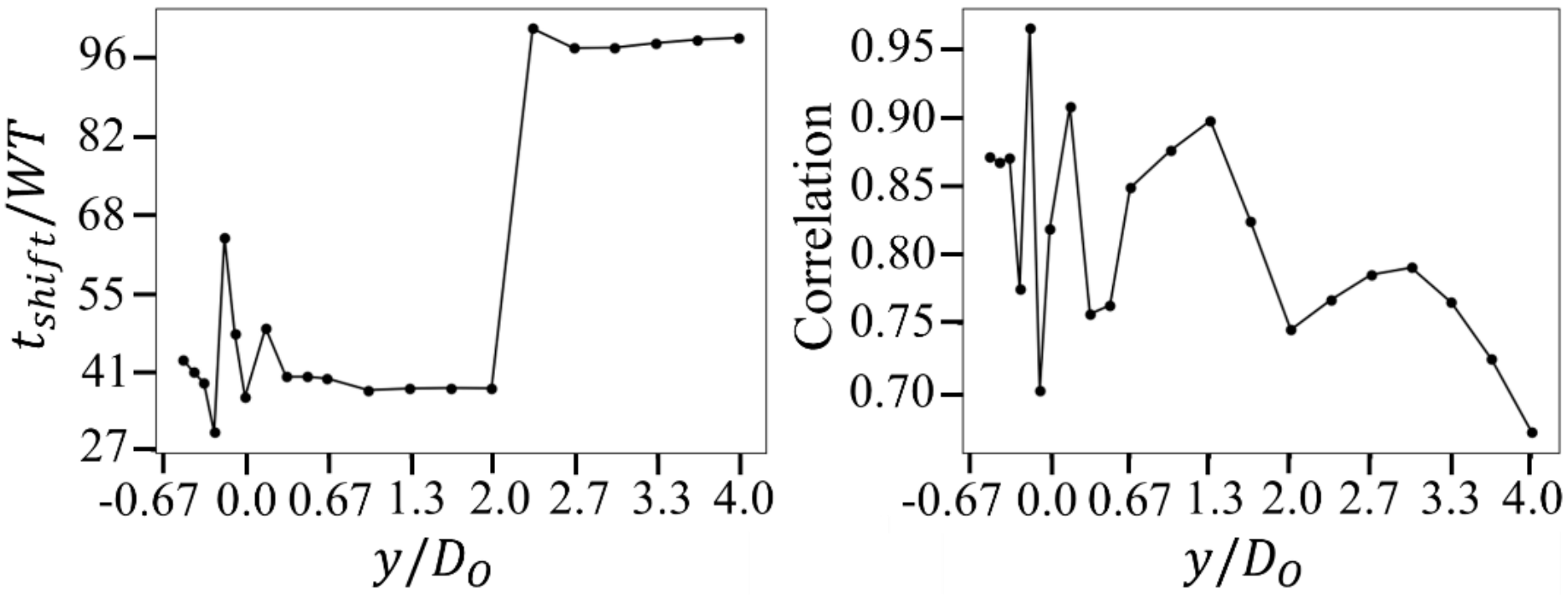

***Fig. 14; (Left)*** *Normalized time shift which produced the optimum correlation between centerline cross-flow velocity components $u$ and $w$;* ***(Right)*** *Peak $u - w$ correlation at those time shifts.*

Similarly, each centerline velocity component was then correlated to itself at each plane relative to the uppermost plane deep in the nozzle. This results in a measure of how much influence the flow at the meniscus has on the remainder of the atomization region; high values indicate complete influence. As indicated by Fig. 15, the centerline $x$-velocity component below the meniscus is, to a large extent, correlated with the flow at the meniscus. The correlation (right image) is 100% down to $y/D_O \sim -0.3$, and then it flattens out at $\sim 50\%$. At the same time, the ideal time shift which results in those correlations ranges from $0$ at the meniscus to the range of $7 - 21$ up near the orifice and then remains $\sim 20$ for the rest of its trajectory.

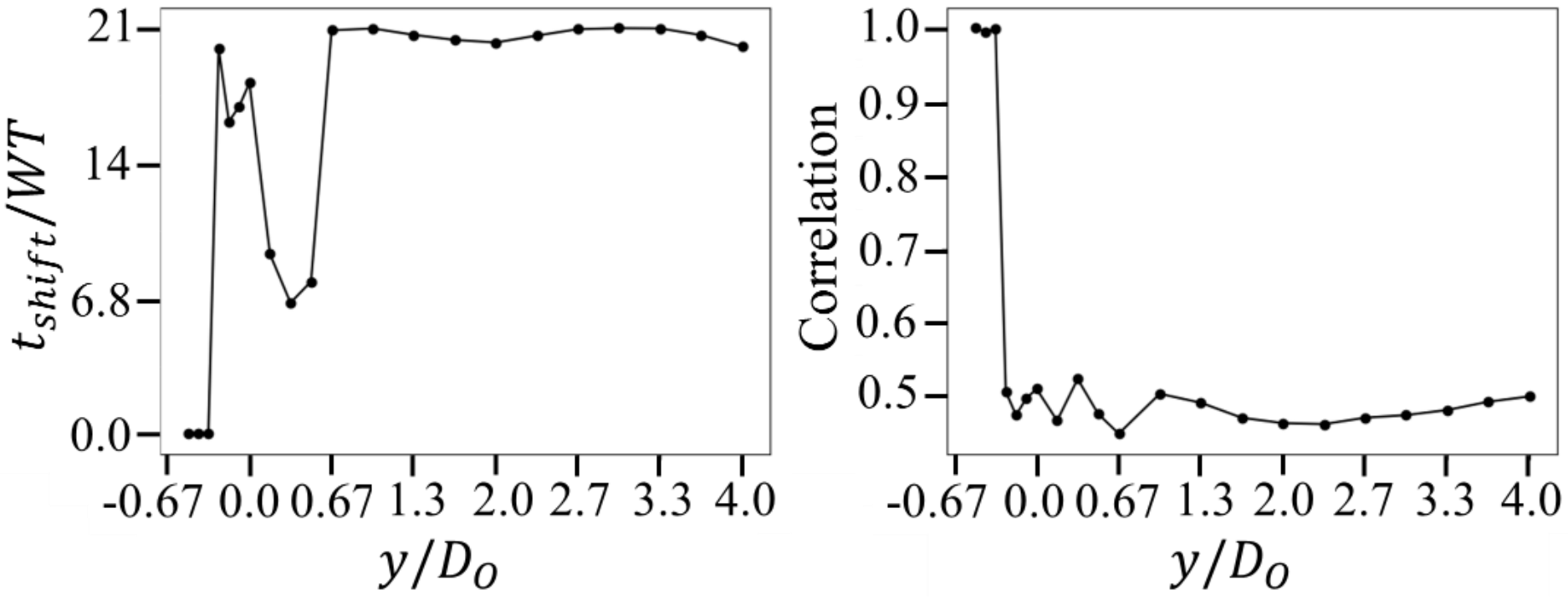

***Fig. 15; (Left)*** *Normalized time shift which produced the optimum correlation between centerline cross-flow velocity component $u$ with the centerline $u$;* ***(Right)*** *Peak $u - u$ correlation at those time shifts.*

Figs. 16 and 17 include similar information as Fig. 15 but for $v$ and $w$, respectively. Components $u$ and $w$ are quite similar, but there are three substantial differences among the three components when considering Figs. 15-17. First, $v$ shows less time shift for optimum planar correlations. Second, the transition point for high-to-moderate correlation for $v$ is closer to $y/D_O \sim -0.1$ instead of $-0.3$ for the other two. Third, the bulk of the moderately correlated region is correlated at 40% instead of 50% for other two. Other subtle differences exist, especially between $u$ and $w$, but, since the nozzle is axisymmetric, any cross-flow differences reflect the sensitivity of the metrics to highly variable data streams.

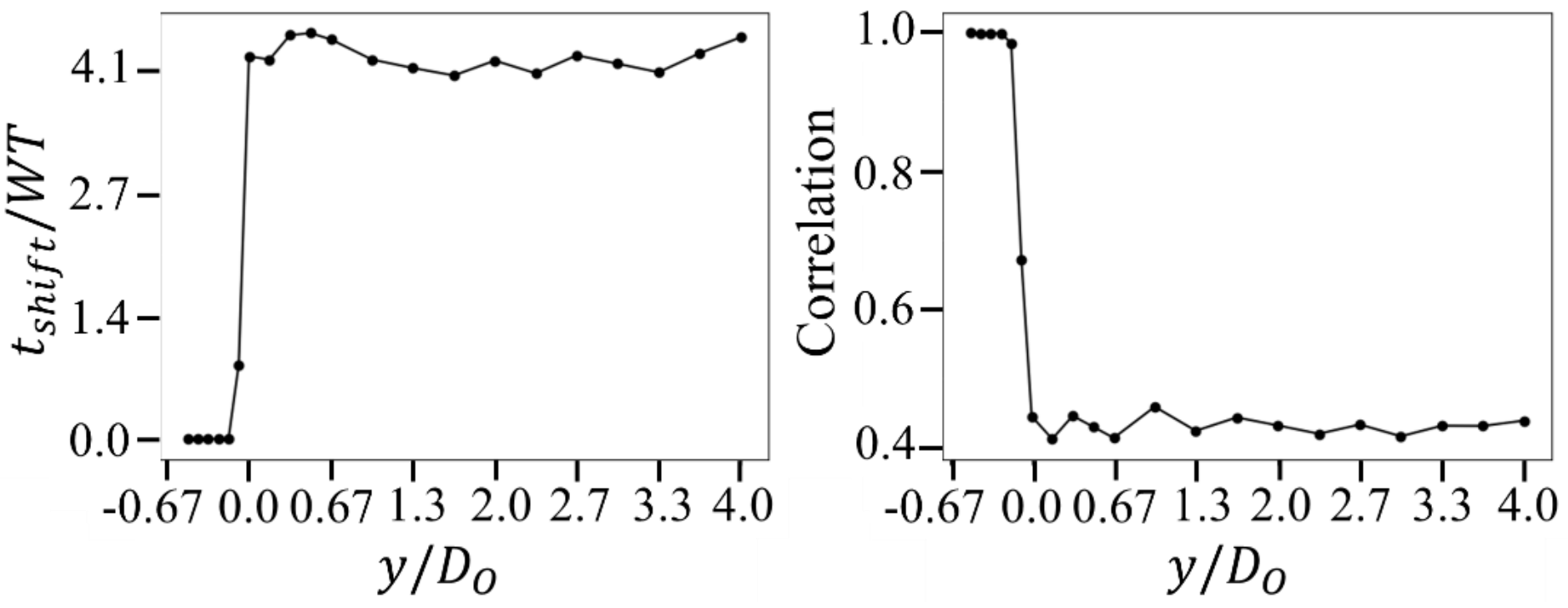

***Fig. 16; (Left)*** *Normalized time shift which produced the optimum correlation between centerline axial velocity component $v$ with the centerline $v$;* ***(Right)*** *Peak $v - v$ correlation at those time shifts.*

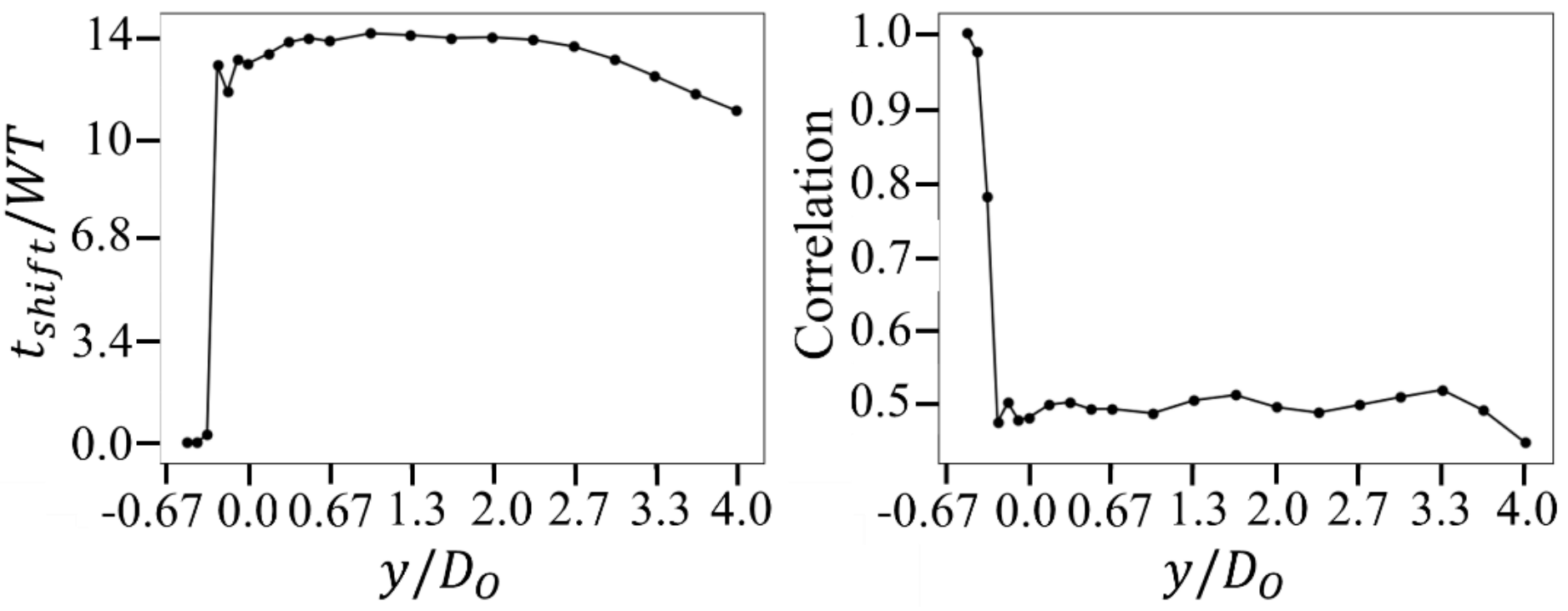

***Fig. 17 (Left)*** *Normalized time shift which produced the optimum correlation between centerline axial velocity component $w$ with the centerline $w$;* ***(Right)*** *Peak $w - w$ correlation at those time shifts.*

## 3.2 The Mixing Demonstration of “Flow-Undulating-Mixing-Swirling”

Space does not allow the full disclosure and discussion of the velocity fields, biofuel volume fractions, and FFTs of all measured quantities, so we transition now to highlighting the mixing portion of Flow-Undulating-Mixing-Swirling behavior. Figs. 18 and 19 allow one to explore the pre-converted VOF biofuel (blue) behavior on various cross-cutting planes for illustrating fuel jet mixing. Fig. 18 includes planes 6 – 11 ($-0.083 < y/D_O < 0.67$), while Fig. 19 involves the $5^{th}$ plane down ($y/D_O = -0.17$) from the top. A miniature version of Fig. 2 is included in the upper right-hand corner of Fig. 18 to help the reader visualize where planes 6 – 11 sit relative to the orifice. The reader may recall that planes 5 and 6 cut across the gas flow annular region, while 7 – 10 are located inside the orifice. Both figures involve random snapshots in time on each plane looking in line with the jet, but Fig. 19 shows two separate randomly sampled contours on the same plane. The left side is at one instance, and the right at another. Axes are marked in separate images for spatial annotation efficiency. As before, links to animations are provided in figure captions.

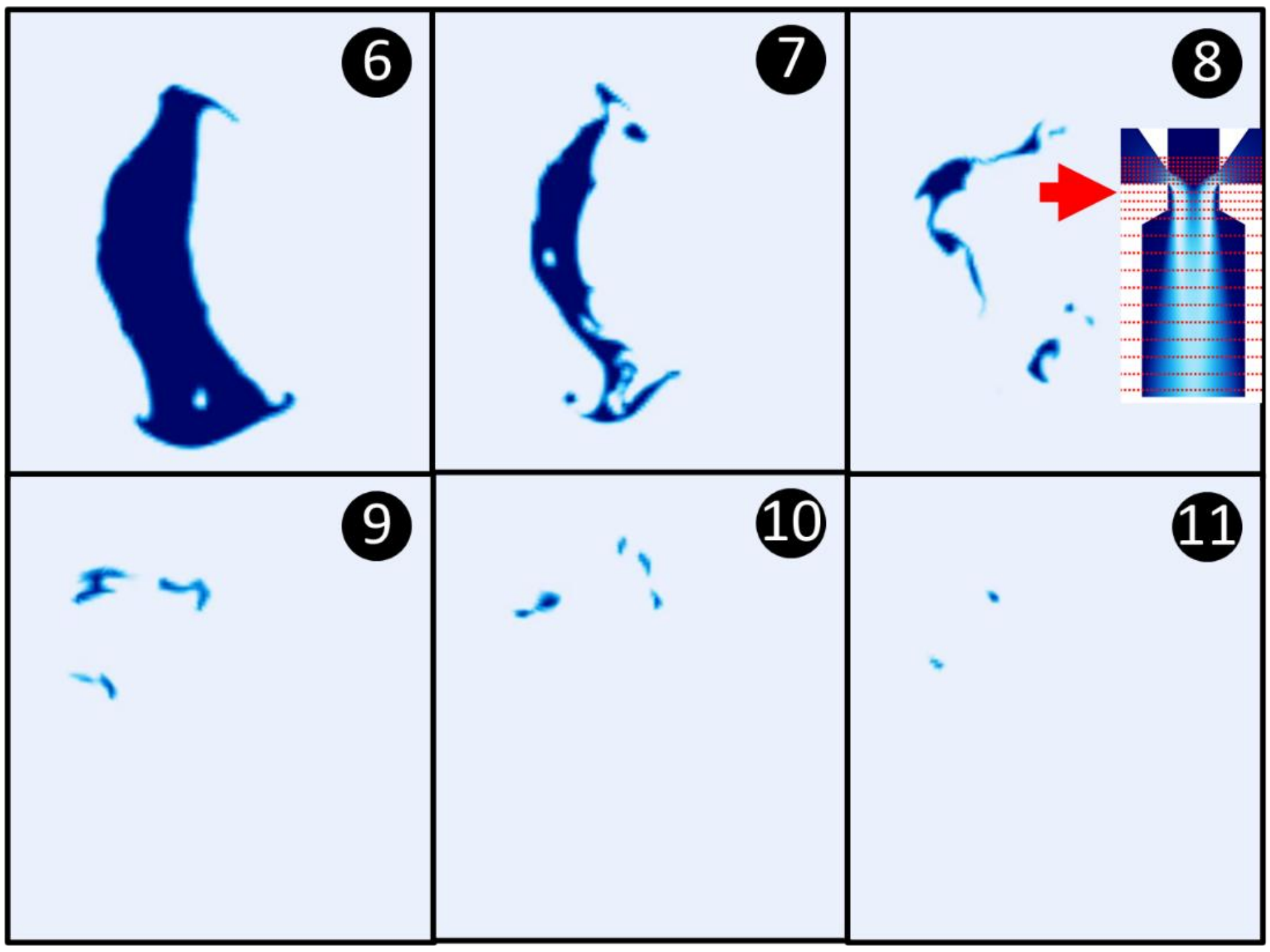

***Fig. 18;*** *Contour plots of pre-converted biofuel VOF on the $6^{th}$-$11^{th}$ cross-sectional planes; animations for these can be found here, respectively, for planes 6, 7, 8, 9, 10, and 11.*

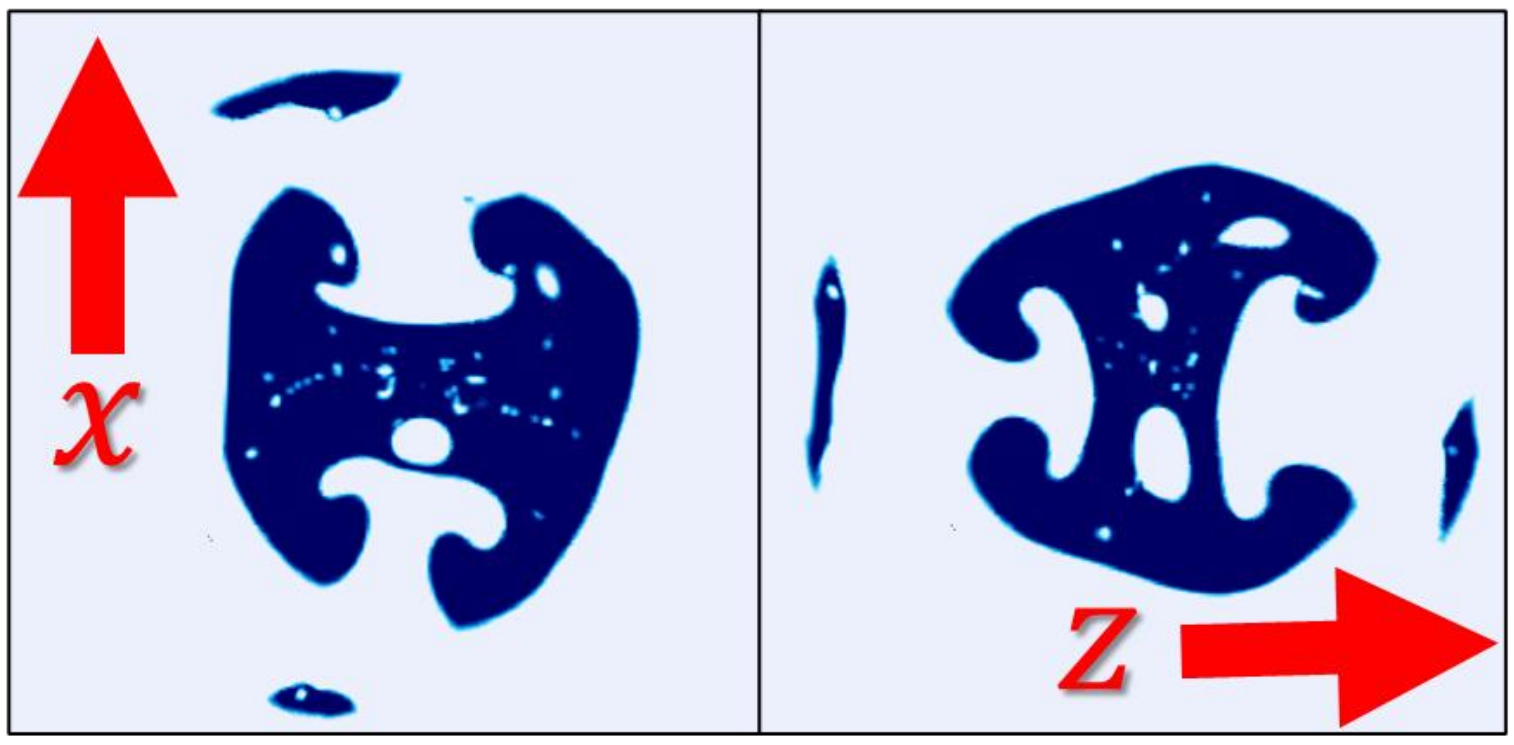

***Fig. 19;*** *Contour plots of pre-converted biofuel VOF at two random time instances on the $5^{th}$ cross-sectional plane; an animation can be found here.*

From the images, it can be surmised that the buffeted biofuel jet is highly distorted from a combination of two sources. The first is air bubbles trapped from air that is engulfed at the meniscus from wave motion. Highly viscous biofuel prevents the bubbles from escaping over the time scales of their interaction. The second source of distortion is air external to the VOF jet facilitating its horizontal undulation. Air, the lighter fluid, pushes against the biofuel, the heavier fluid, producing the easily recognized structure of Rayleigh-Taylor instabilities. A vorticity conservation equation can be obtained by crossing the vector $\overline{\nabla}$ (del) with Equation 2. Given that the mixture density varies linearly with $\alpha$ in computational cells which have both phases, the existence of an approximated SGS interface produces a SGS density gradient. Baroclinic torque $\left(\frac{1}{\rho_M^2}\frac{\partial \rho_M}{\partial x_i} \times \frac{\partial P}{\partial x_i}\right)$ arises at those computational cell centers when misalignment between that density gradient and the local pressure gradient creates additional vorticity (and torque on the interface) in a self-perpetuating manner. This is an important feature as in [38], because, up to this point, attention has only been given to the air creating waves on the meniscus and then forming bubbles and threads inside the continuous fuel. Here, we are reminded that the bulk of the air must go somewhere. That air, like the fuel, is subject to instabilities, and it gyrates with the fuel. Notice additionally that the deformation axis switches signs on occasion. Aside from the shards of fuel seen at the periphery of the frames, an interesting pattern emerges. At certain times, the fuel is being elongated in the $z$-axis (left to right in this image), and at others, it is being stretched in the $x$-axis (top to bottom in this image). This can be thought of as mixing. Repeated and alternative stretching across multiple axes will provide a mild blending motion inside the biofuel jet. This can be important if variable fuel feedstocks are not spatially or temporally consistent as is discussed in [47]. Mixing action accelerates but becomes less obvious down beyond the $10^{th}$ plane (orifice exit, $y/D_O = 0.5$) as the central jet disintegrates.

Different representations of the mixing phenomena are provided in Fig. 20 with their related animations. The instantaneous mixture velocity contour colormap for those planes is the same as that in Fig. 2. At the highest plane (6, which is within the gas flow annulus), periphery velocities are relatively low as the air is accelerating. Below that, at the top of the orifice at plane 7, nearly the entire cross section is at a reasonably high velocity except where the air has not fully penetrated the centrally located, but laterally deformed, biofuel jet. Then, on planes 8, 9, and 10 cutting across the main orifice region, near-wall BLS is evident. Generally, there is up-flow at the wall and down-flow at the inner air jet boundary, both of which are annotated on the $9^{th}$ frame; in between those two is a recirculation region. Throughout the orifice and even outside of it, the central jet is highly distorted and mixed by the focusing gas.

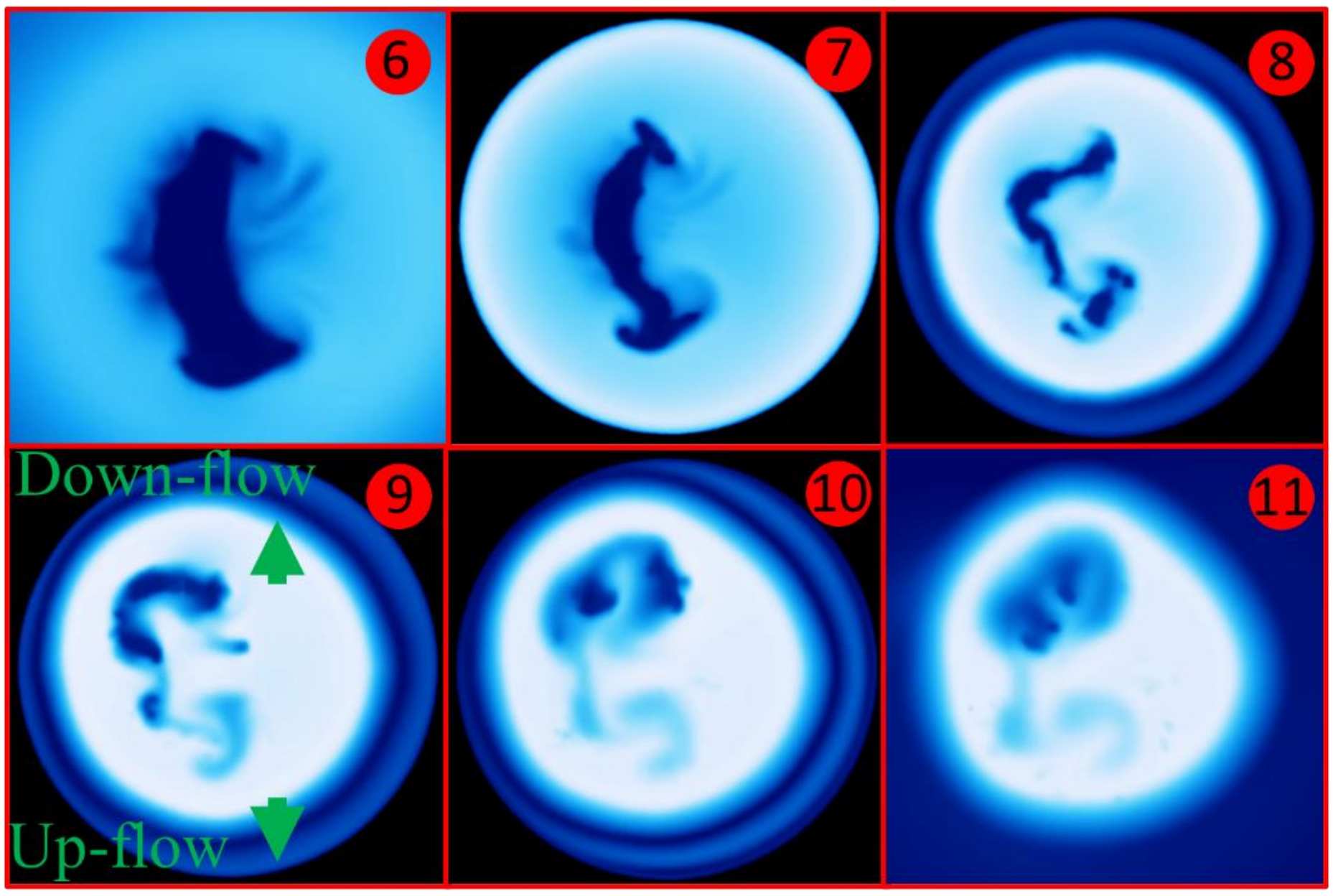

***Fig. 20;*** *Contour plots of normalized mixture velocity on the $6^{th}$-$11^{th}$ cross-sectional planes; animations for these can be found here, respectively, for planes 6, 7, 8, 9, 10, and 11.*

## 3.3 Swirling/Axis-Switching Features of “Flow-Undulating-Mixing-Swirling”

The final feature we wish to explore with this nozzle scenario is the tendency of the jet to swirl intermittently. As was noticed in the validation work [21], there was substantial instability in the tangential velocities on the various cross-cutting planes; TA took many wave times to converge. The local temporal maximum tangential velocity on the $8^{th}$ plane ($y/D_O = 0.17$) is graphed in Fig. 21. Since the planar maximum is plotted, the values should not oscillate about zero. Compared to the centerline axial velocity component on this same plane shown in Fig. 9, the dominant fluctuations are much more frequent (more like Fig. 10), and the velocities are larger for the tangential component.

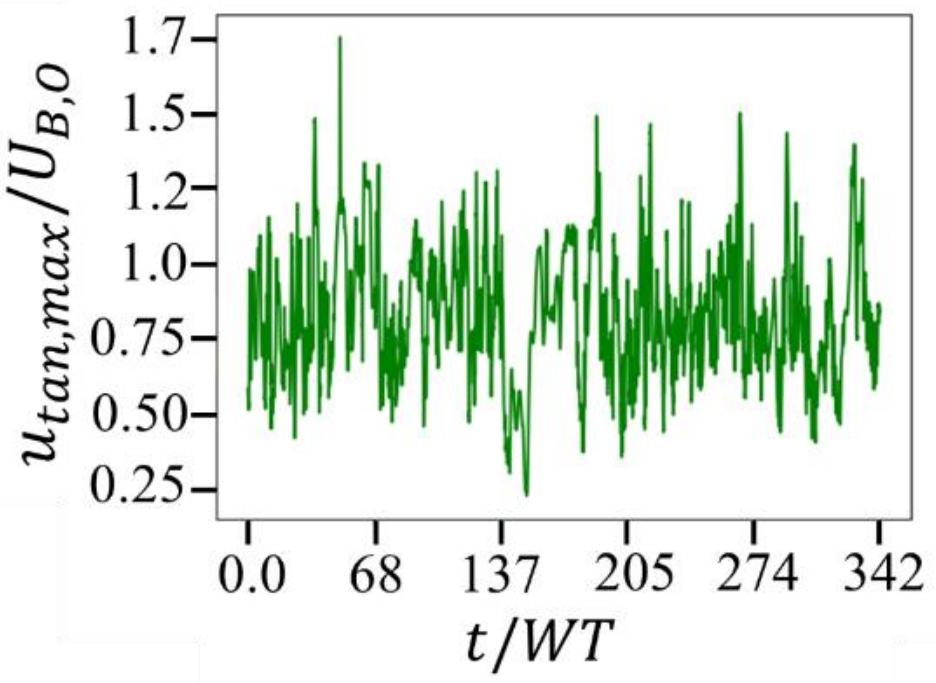

***Fig. 21*** *Local maximum tangential velocity versus normalized time (the most recent) on a cross-cutting plane at* $y/D_O = 0.17$.

An FFT of this noisy signal, Fig. 22 (left) reveals a dominant frequency of $1350\ Hz$ which is about $80\ WT$, closely followed by another peak at $\sim 3100\ Hz$ which is about $35\ WT$. Neither of these peaks are obvious from the raw signal (Fig. 9). Unexpectedly, an FFT of the droplet size temporal fluctuations close to the orifice also exhibits a similar peak frequency as shown on the right side of Fig. 22. Apparently, the tangential velocity fluctuations are tied to the central jet disintegration time scale.

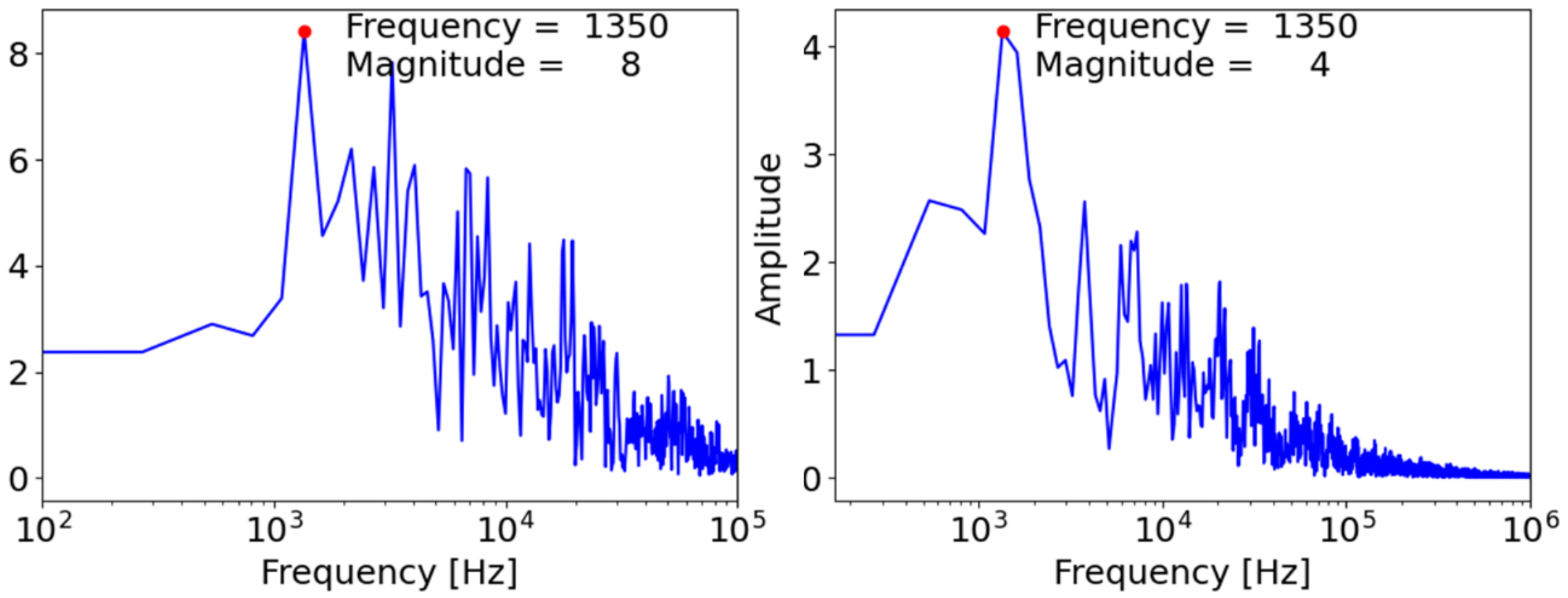

***Fig. 22*** *Local maximum tangential velocity (left) and temporal droplet size fluctuations (right) versus normalized time (the most recent) on a cross-cutting plane at* $y/D_O = 0.17$.

Further analysis of the peak planar tangential velocities facilitates Fig. 23. As with prior figures showing similar information for the three velocity components along the nozzle axis, here we see TA and temporal standard deviations on the left and FFT results (keyed to separate ordinates) on the right. The largest normalized local planar TA values are $0.8$ and exist $0 < y/D_O < 0.17$. They begin at about $0.06$ up near the meniscus, then peak, and then taper off to $0.2$ after the peak with a linear decline over much of that distance.

Temporal standard deviation begins at nearly zero, peaks at $0.23$ at the same axial location as the TA, and tapers off to $0.06$, again with a linear decline over much of that distance. Peak frequencies take on an irregular pattern, indicating once again, that FFT signals are sensitive. The first peak is $St = 0.02$ around $y/D_O{\sim}0$, drops down to $0.004$, and then rises again to $0.5$ at $y/D_O{\sim}1$. Farther away, the peak $St$ returns to the values close to the first peak and then levels off to $0.03$.

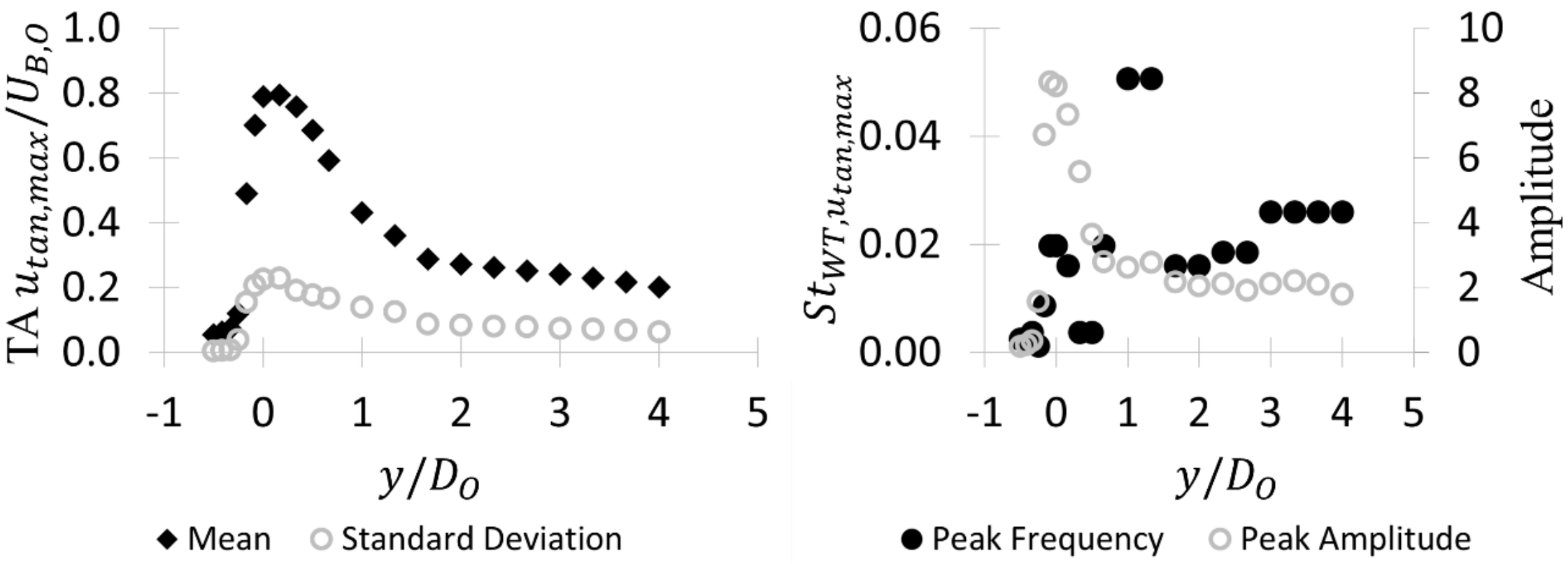

***Fig. 23; (Left)*** *TA and temporal standard deviation of planar peak local tangential velocities for all sampling planes shown in Fig. 2.* ***(Right)*** *FFT results of the same information.*

The final data presentation considered in this paper consists of assessing the self-correlation between $u_{tan}$ on a given plane with itself on the uppermost plane. Fig. 24 looks like Fig. 15 and 17 for similar $u$ and $w$ self-correlations. The correlation begins at 100% and then quickly falls to about 50% very high in the nozzle, displaying the least self-correlation of the velocity components near the meniscus. Also, the optimal time shifts to produce these self-correlations are higher than another other at $\sim 40\ WT$ through most of the atomization region.

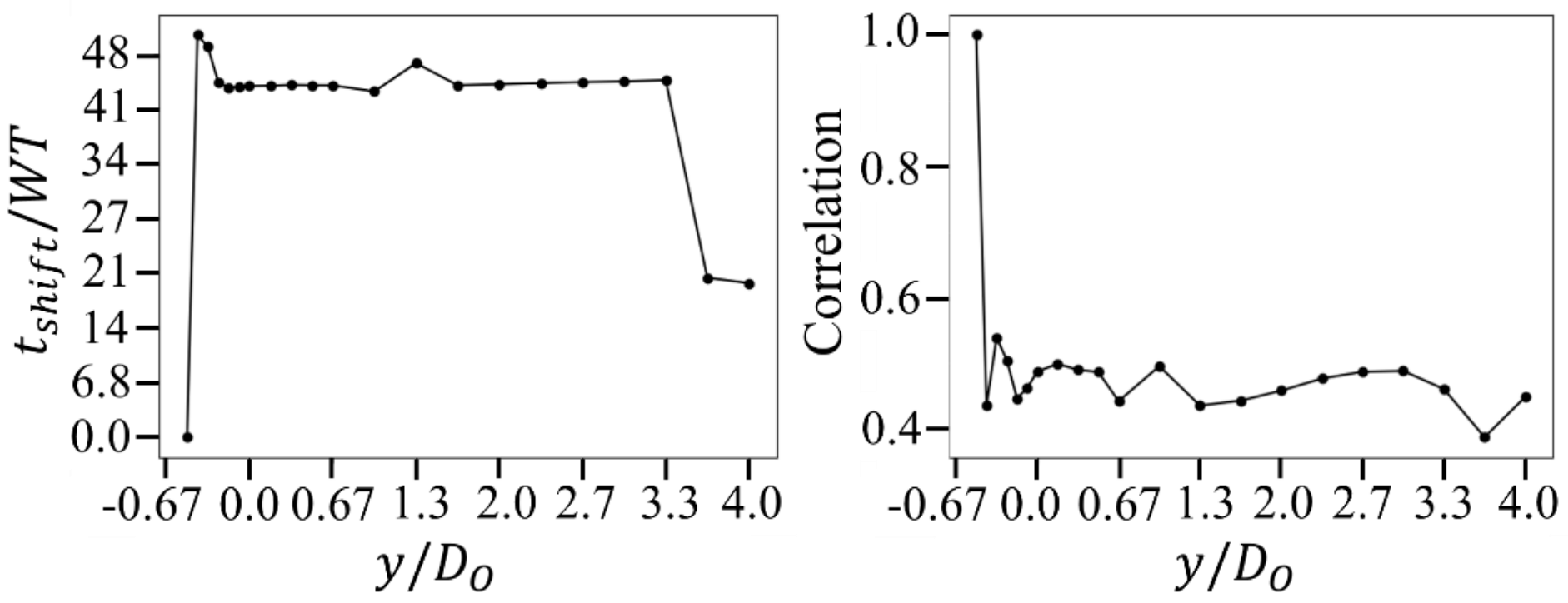

***Fig. 24; (Left)*** *Normalized time shift which produced the optimum correlation between planar local maximum tangential velocity;* ***(Right)*** *Peak self-correlation at those time shifts.*

# 6. CONCLUSIONS

A previously validated VOF-DPM computational tool was employed to study a viscous biofuel atomization scenario that appears to be both a flow-focusing and flow-blurring nozzle. This intermediate regime is referred to as “Flow-Undulating-Mixing-Swirling” due to the known undulation, along with the newly identified and characterized mixing and swirling components. While the nozzle and flow scenario may be classified as flow-blurring in past work, the new data herein suggest that the actual atomization regime is somewhere in between those two. Instead of air being deeply injected into the incoming fuel by high-speed jets producing a frothy effervescent mixture, the air tends to create multiple stages of waves on the 3-D meniscus, gently bubbling in and creating gas pockets which augment liquid disintegration by downstream instabilities.

For this study, the post-converted DPM state of the fuel was deemphasized in order to closely examine biofuel primary atomization. A close examination of the 3-D dynamic liquid meniscus revealed the fully azimuthal nature of atomization process. Radially injected gas encourages spatially irregular waves to form across the surface of the meniscus. As those waves sweep across the liquid surface, they break into thin films of liquid which eventually crash into the centrally focused fuel jet, engulfing air bubbles into that central jet. This forces the central jet to more easily rupture deeper in the nozzle rather than zig-zagging and disintegrating downstream. At the same time, as the waves are just initiating at the outer rim of the meniscus, the central liquid jet contains thin striations of gas, producing more of a traditional whipping motion.

The base frequency of the meniscus radial surface waves appears to be $O(1000)\ Hz$, which is $O(100)$ primary radial air crossing times (“wave times”). This indicates that the radially injected air mostly [inefficiently] slips across the fuel surface; otherwise, the air would produce more frequent waves. Just beyond the meniscus, the flow-focusing air dramatically amplifies the meniscus undulation but maintains a reasonably consistent frequency. Then, lateral fluctuation energy is transferred to axial fluctuation energy, as the gas direction changes to mostly axial.

Secondary axial and azimuthal waves form to produce strong signatures of lateral jet internal mixing and swirling. Mixing action was strong in the orifice but accelerated and became less obvious downstream of the orifice along with central biofuel jet disintegration. Tangential velocity fluctuations exceeded the centerline axial velocity fluctuations, and these tangential velocity time scales were tied to the central jet disintegration time scale.

Air lateral velocity components were strongly correlated to one another throughout the orifice and downstream atomization region. Additionally, four velocity components (centerline axial, both centerline lateral, and peak planar tangential) were self-correlated to their respective values near the meniscus throughout the flowfield. All of them exhibited nearly perfect correlation with their equivalent meniscus fluctuations upstream of the orifice but remained nearly 50% along the remainder of the flowfield.

## ACKNOWLEDGMENT

The author acknowledges former Liberty University PhD student, now a Lecturer at Clemson University, Daniel Wilson for extensive data processing and Liberty University former undergraduate students Emilie Hatton and Brett Natelborg for preliminary model development and CAD/meshing work, respectively.

## NOMENCLATURE

| | | |
|---|---|---|
| $A$ | Orifice flow area | $(m^2)$ |
| $\alpha_r$ | Volume fraction of component $r$ | ( - ) |
| $\boldsymbol{b_r}$ | Generic component $r$ body force | $(ms^{-2})$ |
| BLS | Boundary layer separation | ( - ) |
| $c$ | Speed of sound | $(ms^{-1})$ |
| CN | Courant number | ( - ) |
| COV | Coefficient of Variation | ( - ) |
| $D_{32}$ | Sauter mean diameter | $(\mu m)$ |
| $D_O$ | Orifice diameter | $(mm)$ |
| $D_\omega$ | Cross-diffusion of $\omega$ | $(\mathrm{kg}m^{-1}s^{-3})$ |
| DPM | Discrete phase modelling | ( - ) |
| $f$ | Frequency | $(Hz)$ |
| $\boldsymbol{F}_d$ | Droplet drag force vector | $(N)$ |
| $\boldsymbol{F}_s$ | Surface tension force vector | $(N)$ |
| $\Gamma_r$ | Generic component $r$ mass source term | $(kgm^{-3}s^{-1})$ |
| $\bar{g}$ | Gravity vector | $(ms^{-2})$ |
| $G_k$ | Production of $k$ | $(\mathrm{kg}m^{-1}s^{-3})$ |
| $G_\omega$ | Generation of $\omega$ | $(\mathrm{kg}m^{-3}s^{-2})$ |
| H | Capillary-to-orifice distance | $(m)$ |
| $\mathcal{H}$ | Heaviside function | ( - ) |
| $\kappa$ | Interfacial radius of curvature | $(m^{-1})$ |
| $k$ | Turbulence kinetic energy | $(m^2s^{-2})$ |
| KHI | Kelvin-Helmholtz instability | ( - ) |
| $l$ | Characteristic length scale | $(m)$ |
| $\boldsymbol{\Lambda_d}$ | Droplet acceleration vector | $(m\ s^{-2})$ |
| $\boldsymbol{M_r}$ | Generic momentum interaction between components | $(kgm^{-2}s^{-2})$ |
| Ma | Mach number | ( - ) |
| MLS | Mesh length scale | $(m)$ |
| $\dot{m}_L$ | Liquid mass flow rate | $(kgs^{-1})$ |
| $\dot{m}_G$ | Gas mass flow rate | $(kgs^{-1})$ |
| $m_d$ | Droplet mass | $(kg)$ |
| $\mu_{r,Lam}$ | Laminar component $r$ viscosity | $(Pas)$ |
| $\mu_{r,Turb}$ | Turbulent component $r$ viscosity | $(Pas)$ |
| $\mu_L$ | Liquid viscosity | $(Pas)$ |
| $\mu_m$ | Mixture viscosity | $(Pas)$ |
| $\mu_T$ | Turbulent viscosity | $(Pas)$ |
| $\sigma$ | Surface tension | $(Nm^{-1})$ |
| $\omega$ | Specific dissipation rate | $(s^{-1})$ |
| Oh | Ohnesorge number | ( - ) |
| $P$ | Pressure | $(Pa)$ |
| PLIC | Piecewise linear interface capturing | ( - ) |
| $q$ | Time-step number | ( - ) |
| $r$ | Component | ( - ) |
| Re | Reynolds number | ( - ) |
| $\rho_G$ | Gas density | $(kgm^{-3})$ |
| $\rho_r$ | Density of component $r$ | $(kgm^{-3})$ |
| $\rho_L$ | Liquid density | $(kgm^{-3})$ |
| $\rho_M$ | Mixture density | $(kgm^{-3})$ |
| $\rho_{ref}$ | Reference density | $(kgm^{-3})$ |
| S | Sub-grid-scale | ( - ) |
| *St* | Strouhal number | ( - ) |
| $S$ | Strain rate magnitude | $(s^{-1})$ |
| SMD | Sauter mean diameter | $(\mu m)$ |
| SST | Shear-stress transport | ( - ) |
| $t$ | Time | $(s)$ |
| $\boldsymbol{T_r}$ | Generic component $r$ stress tensor | $(kgm^{-1}s^{-2})$ |
| $\boldsymbol{T_{eff}}$ | Effective stress tensor | $(kgm^{-1}s^{-2})$ |
| $\theta_k$ | Effective diffusivity of $k$ | $(kgm^{-1}s^{-1})$ |
| $\theta_\omega$ | Effective diffusivity of $\omega$ | $(kgm^{-1}s^{-1})$ |
| TS | Time-step size | $(s)$ |
| $u$ | $x$-velocity component | $(ms^{-1})$ |
| $U_{B,O}$ | Bulk orifice velocity | $(ms^{-1})$ |
| $U_{cf}$ | Volume flux through a face based on normal velocity | $(ms^{-1})$ |
| $U_G$ | Gas area-averaged feed velocity | $(ms^{-1})$ |
| $U_L$ | Liquid area-averaged feed velocity | $(ms^{-1})$ |
| $\mathbf{v}_r$ | Velocity vector of component $r$ | $(ms^{-1})$ |
| $\mathbf{v}_{\boldsymbol{m}}$ | Mass-averaged (or center-of-mass) velocity | $(ms^{-1})$ |
| $v$ | $y$-velocity component | $(ms^{-1})$ |
| $\forall$ | Computational cell volume | $(m^3)$ |
| $V_{cf}$ | Volume flux through a cell face | $(m^3)$ |
| VOF | Volume of fluid | ( - ) |
| $w$ | $z$-velocity component | $(ms^{-1})$ |
| We | Weber number | ( - ) |
| WT | Wave time | (s) |
| $y$ | Wall-normal distance | $(m)$ |
| $y^+$ | Dimensionless wall-normal distance | ( - ) |
| $Y_k$ | Dissipation of $k$ | $(\text{kg}m^{-1}s^{-3})$ |
| $Y_\omega$ | Dissipation of $\omega$ | $(\text{kg}m^{-3}s^{-2})$ |

## SUPPLEMENTARY MATERIAL

Animations enumerated below are available by clicking the links in the first words of their titles. Links to related videos are included above in figure captions. None of the videos already referenced in this paper are included here again, and the ones listed below are consistent with the general order of related videos in the main body.

1. Biofuel Volume Fraction (Before Conversion to DPM), Planar Cross-Cut # 12, Top Looking Down
2. Biofuel Volume Fraction (Before Conversion to DPM), Planar Cross-Cut # 13, Top Looking Down
3. Biofuel Meniscus and Pre-Converted Biofuel VOF, Full View From Side
4. Biofuel Meniscus and Pre-Converted Biofuel VOF, Full View From Other Side
5. Biofuel/Air Mixture Normalized Velocity, Planar Cross-Cut # 5 (Blue=0, White=2.2), Top Looking Down
6. Biofuel/Air Mixture Normalized Velocity, Planar Cross-Cut # 12 (Blue=0, White=2.2), Top Looking Down
7. Biofuel/Air Mixture Normalized Velocity, Planar Cross-Cut # 13 (Blue=0, White=2.2), Top Looking Down
8. Biofuel/Air Mixture Normalized Velocity, Planar Cross-Cut # 14 (Blue=0, White=2.2), Top Looking

Down

9. <u>Biofuel</u>/Air Mixture Normalized Velocity, Planar Cross-Cut # 15 (Blue=0, White=2.2), Top Looking Down
10. <u>Biofuel</u>/Air Mixture Normalized Velocity, Planar Cross-Cut # 16 (Blue=0, White=2.2), Top Looking Down
11. <u>Biofuel</u>/Air Mixture Normalized Velocity, Planar Cross-Cut # 17 (Blue=0, White=2.2), Top Looking Down
12. <u>Biofuel</u>/Air Mixture Normalized Velocity, Planar Cross-Cut # 18 (Blue=0, White=2.2), Top Looking Down
13. <u>Biofuel</u>/Air Mixture Normalized Velocity, Planar Cross-Cut # 19 (Blue=0, White=2.2), Top Looking Down
14. <u>Biofuel</u>/Air Mixture Normalized Velocity, Planar Cross-Cut # 20 (Blue=0, White=2.2), Top Looking Down
15. <u>Biofuel</u>/Air Mixture Normalized Velocity, Planar Cross-Cut # 21 (Blue=0, White=2.2), Top Looking Down
16. <u>Biofuel</u> Post-Converted DPM Concentration, Side View

# APPENDIX

Additional data analysis from our foundational study in [21], which is precisely the same problem and solution method discussed herein, was used to produce Fig. A.1, where the deviations from the experimental mean droplet size and CFD versus various mesh length scales (MLS) are plotted. In the present paper, however, we did not concern ourselves with droplet size. Our aim was to study the internal mixing. The slope of a trendline between the three data points is approximately 2, which is indicative of a nominally second-order accurate solution.

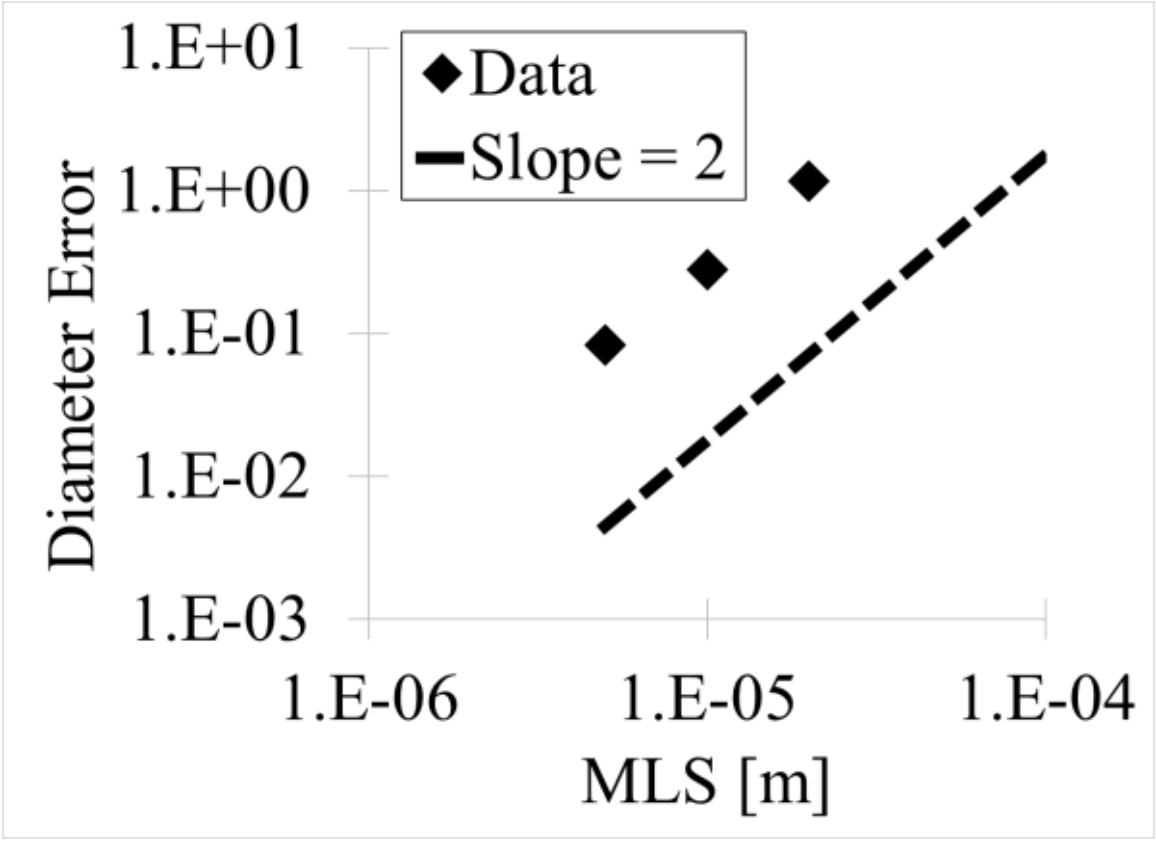

***Fig. A.1*** *Droplet size deviation from experimental value versus MLS, all from* [21] *and reflecting the same*

*problem and solution used herein.*

We will now describe the PLIC VOF approach, providing details on how $V_{cf}^{q}$ and $\alpha_{L,cf}^{q}$ are calculated. The PLIC VOF computational approach carefully and conservatively advects a volume fraction across a mesh, accounting for the interface location to eliminate numerical smearing. Fig. A.2 illustrates the piecewise linear interface in 2D. With the PLIC VOF approach, a linear interface having a surface normal direction given by Equation 19 is constructed to match the volume fractions in a cell, and the volume fraction calculation in a cell can be expressed as Equation 24,

$$\alpha_L = \int \mathcal{H} d\forall \tag{24}$$

where $\mathcal{H}$ is the Heavieside function, being equal to 1 where the liquid is located and equal to 0 everywhere else. The step of the Heavieside function is given by the PLIC. The volume integration is done geometrically, details are given by [33]. To ensure conservation of volume and eliminate numerical diffusion errors, the surface fluxes are calculated by intersecting the linear interface with the advected volume region, which defines the advected liquid component volume (see Fig. A.3). The advected liquid volume fraction $\alpha_{L,cf}^{q}$ is the ratio of the advected liquid component volume to the total advected volume $V_{cf}^{q}$. The PLIC VOF approach is widely used with Eulerian schemes [48] and Arbitrary Lagrangian Eulerian (ALE) schemes [49-51]. The advected volume region is on the right side of the cell in Fig. A.3, whose region is colored by hashing and boundary is denoted by a dashed line. With PLIC VOF, the advected volume is calculated geometrically; whereas, in classical finite volume methods, the advected volume is defined by $\Delta t U_{cf} = \Delta t \mathbf{v}_{\boldsymbol{m}} \cdot \boldsymbol{n}_{cf}^{q} A_{cf}^{q}$ and the volume fraction is reconstructed with a Taylor-series polynomial that is limited towards a cell-average field. The standard finite volume approach leads to numerical smearing of the volume fraction field. With PLIC VOF, the piecewise linear interface is intersected with the advected volume region, giving a precise geometric calculation of the advected liquid volume fraction $\alpha_{L,cf}^{q}$, and in turn, eliminating numerical smearing errors.

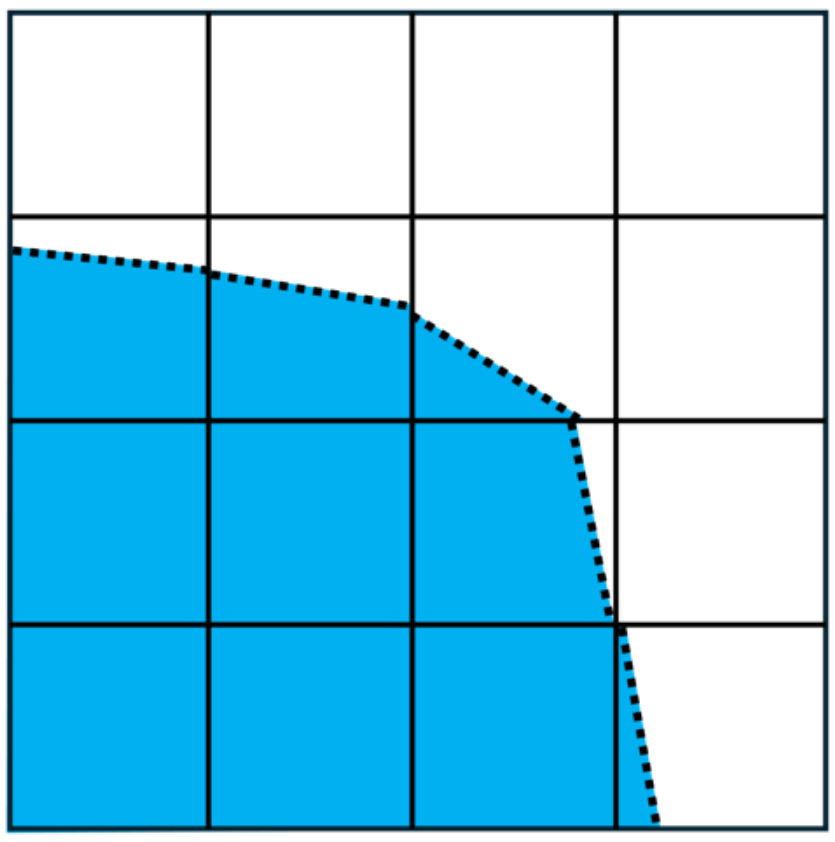

***Fig. A.2*** *A region comprised of 4 by 4 cells is shown. A piecewise linear sharp interface, shown with dotted lines, separates the liquid (cyan color) and gas components.*

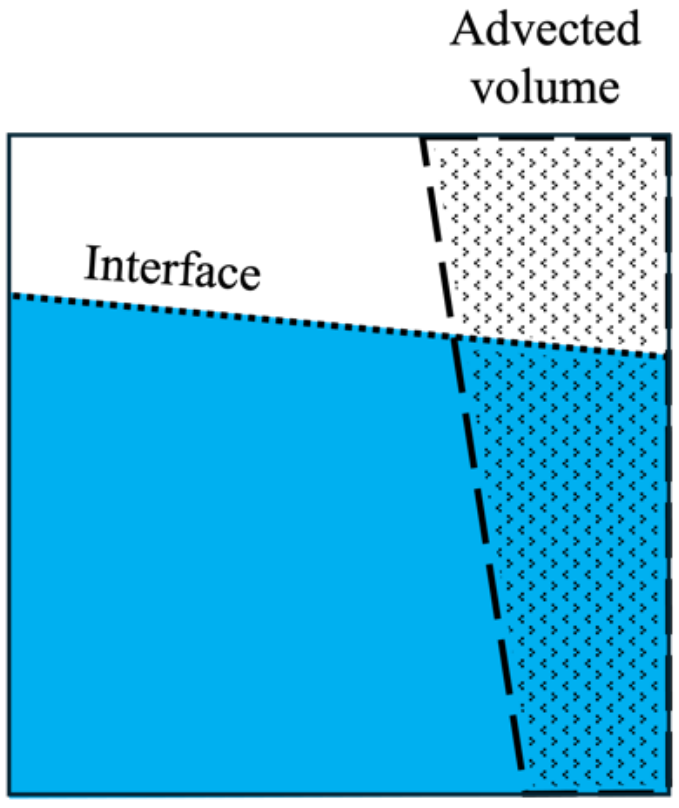

***Fig. A.3*** *A single cell is shown comprised of liquid (cyan color) and gas components, separated by a sharp interface (dotted line).*

We will show the governing equations used in this work satisfy a suite of key physical properties covering conservation, consistency, and boundedness of the fields. The derivations will be for an arbitrary number of components comprising the flow.

*Conservation of mass and volume, and bounded fields:*

The mean field density $\rho_m$ is given by Equation 3, and the volume fraction is defined by Equation 24. A sharp interface separates components in the flow, and it defines the jump in the Heaviside function. The Heaviside function is bounded, $0 \leq \mathcal{H}_r \leq 1$, and thus the volume fraction is bounded $0 \leq \alpha_r \leq 1$. By using the PLIC VOF method, the component volumes are advected conservatively, without artificially smearing the interface. This concludes the discussion showing consistency and boundedness of the volume fractions and the conservation of component volumes.

We will now show the conservation of mass for each material and for the bulk material. The mean density evolution equation is Equation 6. The objective is to show this mean density evolution equation is satisfied when solving the equations for the evolution of the individual components. To do demonstrate this, substitute the mean density evolution Equation 3 into Equation 6, giving Equation 25

$$\frac{\partial \rho_m}{\partial t} + \nabla \cdot \rho_m \mathbf{v}_{\boldsymbol{m}} = \sum_{\mathrm{r}=1}^{\mathrm{n}} \left( \rho_r \left( \frac{\partial \alpha_r}{\partial t} + \nabla \cdot \alpha_r \mathbf{v}_{\boldsymbol{m}} \right) \right) + \sum_{\mathrm{r}=1}^{\mathrm{n}} \left( \alpha_r \left( \frac{\partial \rho_r}{\partial t} + \nabla \cdot \rho_r \mathbf{v}_{\boldsymbol{m}} \right) \right) = 0 \tag{25}$$

Thus, for each component in the flow, the following must be enforced to ensure the mean density field is evolved in a physically consistent manner shown in Equation 26:

$$\frac{\partial \alpha_r}{\partial t} + \nabla \cdot \alpha_r \mathbf{v}_{\boldsymbol{m}} = 0 \;\text{ and }\; \frac{\partial \rho_r}{\partial t} + \nabla \cdot \rho_r \mathbf{v}_{\boldsymbol{m}} = 0 \tag{26}$$

For the second requirement, the analytic density evolution equation is automatically satisfied for an incompressible flow (the focus of this work) and a compressible flow. At a discrete level, the PLIC VOF approach ensures the individual volume fraction and density evolution equations are satisfied. As such, the volume and mass of the individual components is conserved, and the evolution of the individual component densities describe the evolution of the mean density field.

*Conservation of momentum:*

A single velocity is used in the bulk evolution of the material. The bulk momentum in a cell is given in Equation 27,

$$\rho_m \mathbf{v}_{\boldsymbol{m}} = \sum_{\mathrm{r}=1}^{\mathrm{n}} \alpha_r \rho_r \mathbf{v}_{\boldsymbol{m}} = \mathbf{v}_{\boldsymbol{m}} \sum_{\mathrm{r}=1}^{\mathrm{n}} \alpha_r \rho_r \tag{27}$$

As presented in the prior subsection, the multi-material formulation used in this work guarantees the evolution of the individual densities, and volume fractions combine to exactly satisfy the evolution of a single, bulk density field. Given this, and using a single velocity to describe the flow, the momentum evolution equation for a single mean field given by Equation 8 can be used.

Finite volume methods exist to accurately and robustly solve the incompressible Navier-Stoke equations. A myriad of stability and accuracy analyses exist for finite volume schemes, see for example [52], and they directly apply to the multi-material formulations used in this work.

*Well-posed governing equations:*

A well-posed system of partial differential equations has the following properties: the equations have a solution, the solution is unique, and the solution’s behavior changes continuously with initial conditions. Drew and Passman [25] raised issues with the well-posedness of the general two-phase equations. Powers [53] presented a two-phase formulation and calculated the Eigenvalues, showing the equations were hyperbolic. As a general rule, hyperbolic equations are well posed if they are solved as an initial value problem. Our formulation differs from the multi-phase equations presented by [53], because the multi-material formations collapse to the Navier Stokes equations, with gravity and surface tension, for a single bulk material. For a discussion on the well-posedness of the Navier-stokes equations, we refer readers to [54] who proved the well-posedness of the linearized equations for a general initial-boundary value problem. That analysis directly applies the multi-material formulation used in this paper, as well as a myriad of published papers that solve the Navier Stokes equations.

Further simulations were conducted to verify the method. A $50\mu\text{m}$ droplet was imbedded in a channel with an inlet flow of air. The droplet was allowed to translate with the air at four mesh resolutions ranging from $1.25\ \mu\text{m}$ to $10\ \mu\text{m}$, e.g. 40 cells spanning the droplet down to 5. The two extrema in initial conditions are shown in Fig. A.4, and the lighter contour color represents the water phase. The two images in the upper row are for the coarsest mesh, where the droplet is obviously distorted. The two in the lower row are for the finest mesh. The left-hand images involve contours which have interpolated data between the various cell centers; raw contours are shown on the right.

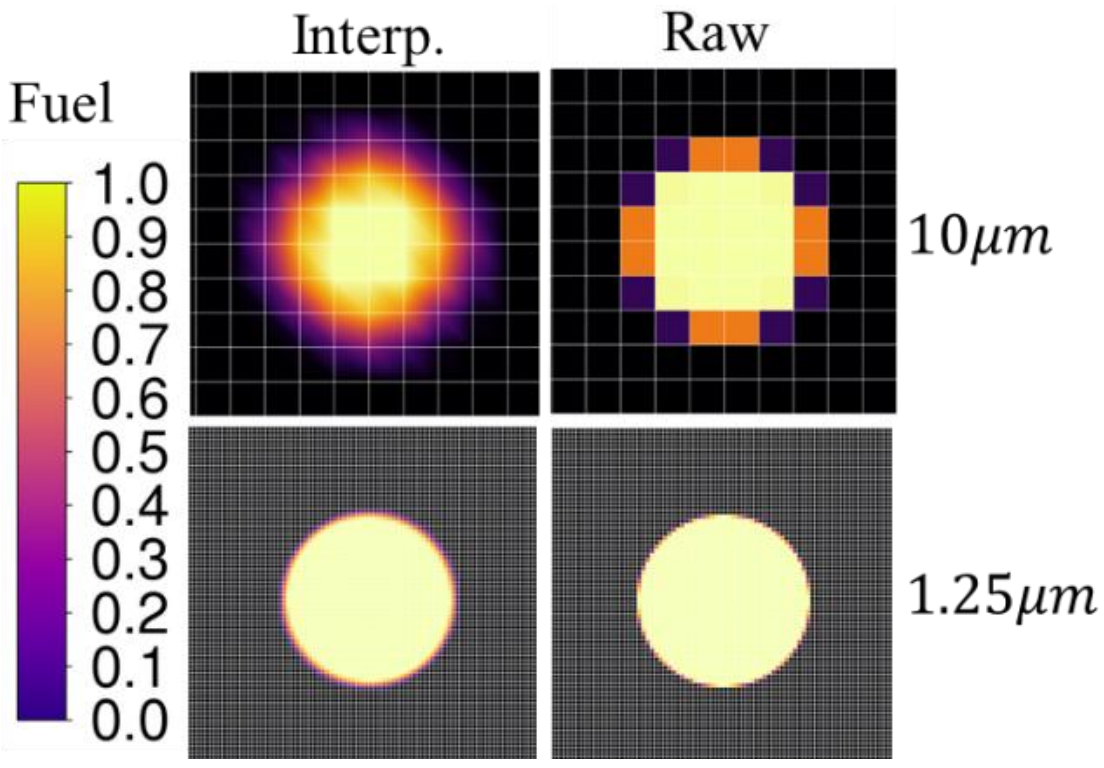

***Fig. A.4*** *Initial fuel VOF for the translating droplet study. The top row shows two images of the coarsest mesh, while the bottom shows two images of the finest mesh.*

Fig. A.5 provides fractional error analysis results for four metrics which were averaged over the time

the droplet spent in the channel. The “error” in this plot refers the difference between the calculated value and the theoretical value, i.e. verification, not conservation. The first, called “volume”, is for the volume (or mass) of the droplet. It is represented reasonably well (error from theoretical of $\sim 10\%$) by even the coarsest mesh and exhibits a slightly greater than $2^{nd}$ order convergence. The linear translational position error starts nearly an order lower and then declines with a lower order of convergence. The capillary pressure error from theoretical is initially about $10\%$ also and then declines with $2^{nd}$ order accuracy at first but finally tapers off. Last, the “velocity overshoot”, refers to spurious velocities produced during the computation, expressed as a fraction of the air velocity; those vary between about $3 - 10\%$ and do not exhibit a $2^{nd}$ order convergence. Separately, a conservation check was performed on volume to confirm that it was indeed conserved.

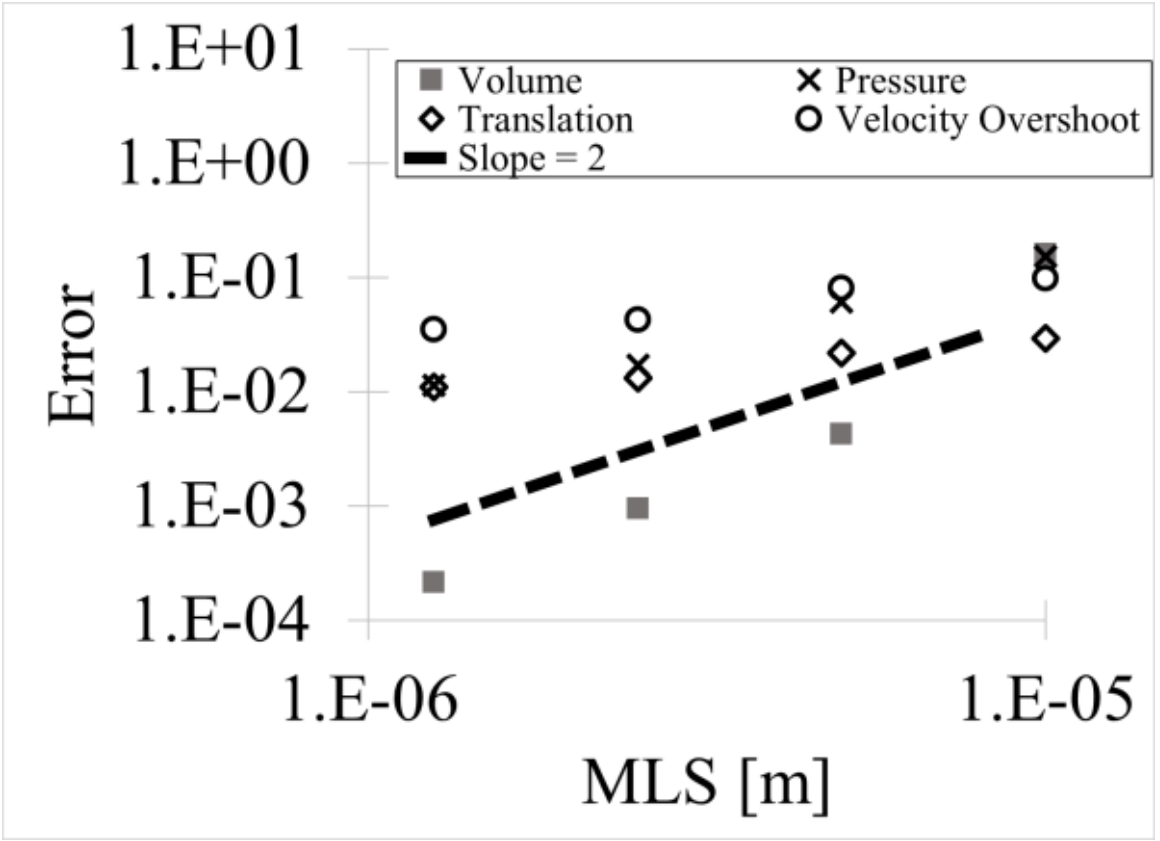

***Fig. A.5*** *Error analysis of droplet translation study; verification data for the droplet volume, internal pressure, translational speed, and velocity overshoot are provided.*

As shown in Figures A.4 and A.5, the translating droplet test case demonstrates excellent volume (mass) conservation with approximately second-order convergence. However, other error metrics—including droplet translation, velocity overshoot, and pressure—show lower apparent orders of convergence, particularly at the finest grid resolutions. This reduction in observed accuracy likely arises from interface reconstruction scheme and multiphase nature of the problem. The VOF interface reconstruction introduces localized discontinuities in curvature and surface tension forces, which limit the global smoothness of the solution. These effects likely combine to yield global convergence rates below the nominal order of the underlying spatial scheme.